\documentclass[%
reprint,
superscriptaddress,
 amsmath,amssymb,
 aps,
 prl,
]{revtex4-2}

\usepackage{graphicx}
\usepackage{bm}
\usepackage[dvipsnames]{xcolor}
\usepackage{bbold}
\usepackage{mathtools}
\usepackage{xurl}
\usepackage{hyperref}

\begin{document}
\newcommand{\tr}{\text{Tr}}
\newcommand{\dpartial}{\dot{\partial}}
\newcommand{\bpartial}{\bar{\partial}}
\newcommand{\lagr}{\mathcal{L}}
\newcommand{\lagrgfm}{\mathcal{L}_{\text{GFM}}}
\newcommand{\lagrgf}{\mathcal{L}_{\text{GF}}}
\newcommand{\ham}{\mathcal{H}}
\newcommand{\hamgfm}{\mathcal{H}_{\text{GFM}}}
\newcommand{\hamgf}{\mathcal{H}_{\text{GF}}}
\newcommand{\attention}[1]{\textcolor{red}{#1}}
\newcommand{\ivan}[1]{\textcolor{red}{#1}}
\newcommand{\lit}{\textcolor{OliveGreen}{xxxADD CITATIONxxx }}
\newcommand{\morelit}{\textcolor{OliveGreen}{xxxADD MORE CITATIONSxxx }}
\newcommand{\secref}{\textcolor{purple}{xxxADD SECTIONxxx }}
\newcommand{\checkerr}{\textcolor{brown}{xxxCHECK EQUATIONSxxx }}
\newcommand{\leftbracket}{\bm{\{}\{}
\newcommand{\rightbracket}{\}\bm{\}}}
\newcommand{\PL}{\stackrel{\mathclap{\normalfont\mbox{pl}}}{=}}
\newcommand{\warning}[1]{\textcolor{Red}{#1}}
\newcommand{\bx}{\mathbf{x}}
\newcommand{\bo}{\mathbf{o}}
\newcommand{\br}{\mathbf{r}}
\newcommand{\by}{\mathbf{y}}

\title{Hamiltonian mechanics of second-order optimizers and the Green function of training-data attribution}

\author{N. L. Holanda}
\email{linneuholanda@gmail.com}
\affiliation{Independent researcher, S\~{a}o Paulo, Brazil}

\author{I. E. Cunha}
\email{ivan.cunha@udesc.br}
\affiliation{Department of Biological Sciences, Santa Catarina State University (UDESC), Rua Coronel Fernandes Martins 270, Laguna, Santa Catarina 88790-000, Brazil}

\date{\today}

\begin{abstract}
Gradient-based optimizers are dissipative mechanical systems. In the Bateman--Galley doubling of the degrees of freedom, with the network as holonomic constraints whose Dirac bracket is backpropagation, we show that moving the friction and the mass from the parameters to the network function generates the second-order optimizers: friction on the outputs gives the Levenberg--Marquardt and Gauss--Newton flows and, in the Fisher metric, the damped natural gradient; mass on the outputs gives their momentum versions as damped geodesic motion on the statistical manifold. The doubling also explains the second copy: its difference from the first is the response field of training, coupled to it by the retarded Green function. The Dirac bracket between the copies, the regularized inverse Fisher metric, is the equal-time jump of this Green function, whose equal-time and static limits are the damped Gauss--Newton and the classical influence functions of training-data attribution, while the full Green function is computed by unrolled differentiation. Overparameterization appears as a gauge freedom that the damping fixes. The output friction couples all layers and predicts that layer-wise Gauss--Newton tolerates the delays of pipelined training better than exact Gauss--Newton, which we confirm numerically in full-batch training.
\end{abstract}

\maketitle

\paragraph*{Introduction.}
Gradient-based training comes in many variants: gradient descent, momentum~\cite{polyak1964some}, Levenberg--Marquardt and Gauss--Newton~\cite{levenberg1944method,marquardt1963algorithm}, natural gradient~\cite{amari1998natural}, and their Kronecker-factored approximations~\cite{martens2015optimizing}. Mechanical analogies have long organized the first-order methods: gradient descent is an overdamped particle in the loss landscape, momentum methods are damped particles with mass, and accelerated methods follow from Lagrangian and symplectic formulations~\cite{wibisono2016variational,betancourt2018symplectic,franca2020conformal}. Second-order methods are usually viewed differently, as preconditioners or as steepest descent in a Riemannian metric~\cite{amari1998natural,martens2014new}. In a previous paper~\cite{holanda2026backpropagation} we cast dissipative training as Hamiltonian mechanics with the Bateman--Galley doubling of the degrees of freedom~\cite{bateman1931dissipative,galley2013classical,galley2014principle}, in which the layers of the network are holonomic constraints and backpropagation is their Dirac bracket~\cite{dirac1950generalized}, the same for every optimizer.

Here we show that one question organizes the second-order optimizers: \emph{where do the friction and the mass act?} Friction on the network function instead of the parameters gives Levenberg--Marquardt, Gauss--Newton and, in the Fisher metric, the natural gradient; mass on the function gives their momentum versions. The doubled formalism then answers a question that the algorithms leave open: what the second copy is. Its difference from the first is the response field of training, coupled to it by the retarded Green function. The Dirac bracket between the copies, the regularized inverse Fisher metric, is the equal-time jump of this Green function, and its equal-time and static limits are the damped Gauss--Newton and the classical influence functions of training-data attribution~\cite{koh2017understanding,bae2022if,grosse2023studying}, while the full Green function is what unrolled differentiation computes~\cite{bae2024training}. Overparameterization appears as a gauge freedom that the damping fixes, and the output friction, which couples all layers, predicts how exact and layer-wise Gauss--Newton respond to the delays of pipelined training.

\paragraph*{Doubled action with the network as constraints.}
Let $\bx\in\mathbb{R}^D$ be the parameters, $\bo = \mathbf{h}_L(\bx)\in\mathbb{R}^m$ the network outputs on the training data (the last activations of Ref.~\cite{holanda2026backpropagation}, all samples stacked), $\mathcal{J} = \partial\bo/\partial\bx$, $c(\bo)$ the cost and $L(\bx) = c(\bo(\bx))$ the loss. Doubling the variables into copies $i = 1, 2$, gradient flow, $\gamma\dot\bx = -\nabla L$, follows from the Lagrangian $-L(\bx_1) + L(\bx_2) + \tfrac{\gamma}{2}(\dot\bx_1\cdot\bx_2 - \dot\bx_2\cdot\bx_1)$ in the physical limit $\bx_1 = \bx_2 = \bx$, taken after the variations~\cite{holanda2026backpropagation}. We let the friction and the mass act on the outputs as well:
\begin{multline}
\label{doubled_lagrangian}
\lagr = -c(\bo_1) + c(\bo_2) + \lagr_F + \frac{\mu_F}{2}\big(\dot\bo_1\cdot M\dot\bo_1 - \dot\bo_2\cdot M\dot\bo_2\big)\\
+ \frac{\gamma}{2}(\dot\bx_1\cdot\bx_2 - \dot\bx_2\cdot\bx_1) + \frac{\mu}{2}(\dot\bx_1^2 - \dot\bx_2^2),
\end{multline}
with $\bo_i = \bo(\bx_i)$, an output metric $M(\bo)$ evaluated on each copy, mass $\mu_F$ and friction $\gamma_F$ on the outputs, and mass $\mu$ and friction $\gamma$ on the parameters. For a general metric the output friction takes Galley's form~\cite{galley2013classical},
\begin{equation}
\label{galley_friction}
\lagr_F = -\gamma_F\,(\bo_1 - \bo_2)\cdot M(\bo_+)\,\tfrac12(\dot\bo_1 + \dot\bo_2),\qquad \bo_+ = \tfrac12(\bo_1 + \bo_2),
\end{equation}
equivalent for $M = \mathbb{I}$ to the Bateman form $\tfrac{\gamma_F}{2}(\dot\bo_1\cdot\bo_2 - \dot\bo_2\cdot\bo_1)$. With the hidden activations as coordinates, the layer equations are holonomic constraints exactly as in Ref.~\cite{holanda2026backpropagation}; nothing in them refers to $\mu_F$, $\gamma_F$ or $M$. The physical limit of the Euler--Lagrange equations is
\begin{equation}
\label{master_equation}
\mu\ddot\bx + \gamma\dot\bx + \mathcal{J}^T\big[\mu_F M\big(\ddot\bo + \Gamma_M[\dot\bo,\dot\bo]\big) + \gamma_F M\dot\bo + \nabla c\big] = 0,
\end{equation}
where $\ddot\bo = \mathcal{J}\ddot\bx + (\partial^2\bo)[\dot\bx,\dot\bx]$ and $\Gamma_M$ is the Levi-Civita connection of $M$. Equation~\eqref{master_equation} holds for a generic network, cost and metric.\footnote{See Supplemental Material for the derivations.} Every optimizer below is a limit of it.

\paragraph*{Hamiltonian.}
Solving the output constraints and Legendre-transforming Eq.~\eqref{doubled_lagrangian} gives, for $\mu > 0$,
\begin{multline}
\label{hamiltonian}
\ham = \tfrac12(\mathbf{p}_1 - A_1)\cdot\mathcal{G}_1^{-1}(\mathbf{p}_1 - A_1) - \tfrac12(\mathbf{p}_2 - A_2)\cdot\mathcal{G}_2^{-1}(\mathbf{p}_2 - A_2)\\
+ c(\bo_1) - c(\bo_2),
\end{multline}
with $\mathbf{p}_i$ the momentum conjugate to $\bx_i$, the kinetic metric $\mathcal{G}_i = \mu\,\mathbb{I} + \mu_F\,\mathcal{J}_i^TM(\bo_i)\mathcal{J}_i$ of copy $i$, and the vector potentials
\begin{equation}
\label{vector_potentials}
\begin{aligned}
A_1 &= \tfrac{\gamma}{2}\bx_2 - \tfrac{\gamma_F}{2}\mathcal{J}_1^TM(\bo_+)(\bo_1 - \bo_2),\\
A_2 &= -\tfrac{\gamma}{2}\bx_1 - \tfrac{\gamma_F}{2}\mathcal{J}_2^TM(\bo_+)(\bo_1 - \bo_2).
\end{aligned}
\end{equation}
Mass on the function turns the kinetic metric into the (regularized) Gauss--Newton or Fisher matrix, so that the inverse mass is the preconditioner of the second-order methods. Friction enters as minimal coupling: each copy moves like a charge in a magnetic field set by the other. Hamilton's equations reproduce Eq.~\eqref{master_equation} in the physical limit.

\paragraph*{Friction on the function: Gauss--Newton and natural gradient.}
Without masses, Eq.~\eqref{master_equation} reads
\begin{equation}
\label{damped_natural_gradient}
\mathcal{R}\,\dot\bx = -\mathcal{J}^T\nabla c,\qquad \mathcal{R} = \gamma_F\mathcal{J}^TM\mathcal{J} + \gamma\,\mathbb{I}.
\end{equation}
For the squared cost and $M = \mathbb{I}$ this is the Levenberg--Marquardt flow~\cite{levenberg1944method,marquardt1963algorithm}, with damping $\gamma/\gamma_F$, and Gauss--Newton at $\gamma = 0$. With $M$ the Fisher metric of the output distribution, $\mathcal{J}^TM\mathcal{J}$ is the Fisher metric of the model and Eq.~\eqref{damped_natural_gradient} is the damped natural gradient~\cite{amari1998natural}; that the two coincide for exponential families is known~\cite{martens2014new}. In the mechanical picture they are one thing, a friction on the function; for exponential families it is Bateman's friction between the natural parameters of one copy and the mean parameters of the other, the two Legendre-dual coordinates of information geometry (Supplemental Material). When $\mathcal{J}$ has full row rank and $\gamma\to0$, the outputs relax as $\gamma_F M\dot\bo = -\nabla c$, and for the squared cost every mode of the residual $\br = \bo - \by$ relaxes at the rate $1/\gamma_F$, whatever the spectrum of the neural tangent kernel $K = \mathcal{J}\mathcal{J}^T$~\cite{jacot2018neural} that sets the rates of gradient descent: the continuous-time form of known convergence results~\cite{zhang2019fast,karakida2020understanding}.

Without masses the Hamiltonian~\eqref{hamiltonian} degenerates: the momenta are constrained, $\bm\chi_i = \mathbf{p}_i - A_i\approx0$, and $\ham = c(\bo_1) - c(\bo_2)$. The matrix of Poisson brackets $\Gamma(\bm\chi,\bm\chi)$ is the curl of the vector potentials; for $\gamma > 0$ the constraints are second class, and in the physical limit the Dirac bracket between the copies is
\begin{equation}
\label{bracket_fisher}
\Delta(\bx_1, \bx_2) \PL \mathcal{R}^{-1} = \big(\gamma_F\mathcal{J}^TM\mathcal{J} + \gamma\,\mathbb{I}\big)^{-1},
\end{equation}
the regularized inverse Fisher metric, while the brackets within each copy vanish. Then $\dot\bx_1 = \Delta(\bx_1,\bx_2)\,\partial\ham/\partial\bx_2$ is the flow~\eqref{damped_natural_gradient}; for $\gamma_F = 0$ the bracket is the constant $1/\gamma$ of gradient flow~\cite{holanda2026backpropagation}. Equation~\eqref{bracket_fisher} also follows with the activations of every layer as coordinates and the layers as constraints, for the squared cost and for softmax outputs with cross-entropy. The Fisher metric, which the natural gradient imposes as a preconditioner, is the Poisson structure that the friction on the function induces on the parameters.

\paragraph*{Mass on the function.}
With mass on the outputs, Eq.~\eqref{master_equation} is a heavy ball in function space: for $M = \mathbb{I}$, full-row-rank $\mathcal{J}$ and $\mu,\gamma\to0$, the outputs obey $\mu_F\ddot\bo + \gamma_F\dot\bo + \nabla c = 0$, and the term $(\partial^2\bo)[\dot\bx,\dot\bx]$ of $\ddot\bo$ is the geodesic acceleration of nonlinear least squares~\cite{transtrum2012geodesic}, here a consequence of the kinetic energy of the outputs. In the Fisher metric, Eq.~\eqref{master_equation} is damped geodesic motion on the statistical manifold, which gives an action to recent function-space constructions of natural gradient with momentum~\cite{nouy2026natural}. For a constant metric, the explicit variational discretization of Eq.~\eqref{doubled_lagrangian}, with the new output difference linearized, is the functional-difference natural heavy ball of Ref.~\cite{nouy2026natural}, $\Delta\bx_k = \beta\,\mathcal{G}_X^+\mathcal{J}^TM(\bo_k - \bo_{k-1}) - \alpha\,\mathcal{G}_X^+\nabla L$ with $\mathcal{G}_X = \mathcal{J}^TM\mathcal{J}$, $\beta = 1 - h\gamma_F/\mu_F$ and $\alpha = h^2/\mu_F$, just as mass on the parameters gives Polyak's heavy ball~\cite{holanda2026backpropagation}. Massive outputs also make the output constraints $\bo - \mathbf{h}_L(\bx)\approx0$ generate velocity-level secondary constraints $\dot\bo - \mathcal{J}\dot\bx\approx0$; together they are second class.

\paragraph*{The second copy: Green functions and influence.}
Because $\lagr$ is odd under the exchange of the copies, in the variables $\bx_+ = \tfrac12(\bx_1 + \bx_2)$ and $\bx_- = \bx_1 - \bx_2$ it is, up to a total derivative, $-\bx_-$ times the equation of motion of $\bx_+$ plus terms of third order in $\bx_-$. The difference of the copies is the response field of classical statistical dynamics~\cite{martin1973statistical,gozzi1989hidden}, the Lagrange multiplier of the training equation: without noise, which the doubled action cannot contain, it reproduces the response functions of that formalism to all orders (Supplemental Material), as the classical limit of the Keldysh technique does~\cite{kamenev2009keldysh}; response fields of this kind describe the training of wide networks in dynamical mean-field theory~\cite{bordelon2022self}, and here the field is the second copy itself. Linearized, the action is $\bx_-\cdot\mathcal{D}\bx_+$ with $\mathcal{D} = \mathcal{G}\,d^2/dt^2 + \mathcal{R}\,d/dt + \nabla\nabla L$ ($\mathcal{G} = \mathcal{G}_1 = \mathcal{G}_2$ in the physical limit). It couples the copies through the retarded Green function $G_R = \mathcal{D}^{-1}$, while $\bx_-$, with Galley's final conditions, propagates backward with the advanced $G_A(t,t') = G_R(t',t)^T$, the anti-damped mirror modes of Ref.~\cite{holanda2026backpropagation}. The doubling thus selects the causal Green function, which a single-copy action, whose Green function is time-symmetric, cannot give~\cite{galley2013classical}. Without masses the equal-time jump is
\begin{equation}
\label{green_limits}
G_R(t^+,t) = \Delta(\bx_1,\bx_2) = \mathcal{R}^{-1},\qquad \int_0^\infty\!G_R(\tau)\,d\tau = (\nabla\nabla L)^{-1},
\end{equation}
the second relation about a strict minimum, where $G_R(\tau) = \theta(\tau)\,e^{-\mathcal{R}^{-1}\nabla\nabla L\,\tau}\mathcal{R}^{-1}$. The jump is the Dirac bracket~\eqref{bracket_fisher}, as in Peierls' construction of the bracket from $G_R - G_A$~\cite{peierls1952commutation}, which extends to dissipative Langevin dynamics~\cite{bimonte2003peierls}; with mass the velocity jumps instead, by $\mathcal{G}^{-1}$.

\begin{figure}[t]
\includegraphics[width=\columnwidth]{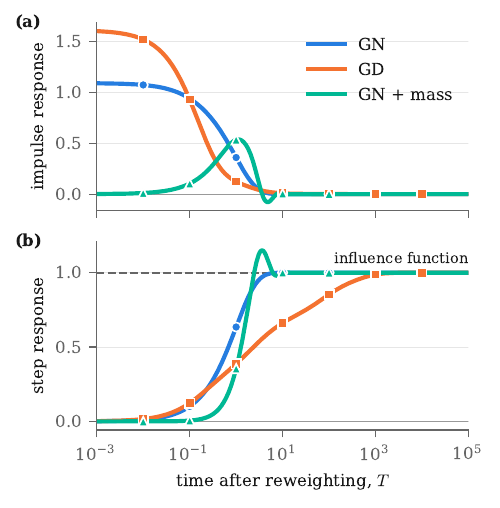}
\caption{\label{fig_green}Response of training to a reweighting of one example, on a tanh network with $D = 17$ parameters at a strict minimum (40 regression samples). Observable: the output on the reweighted example; responses are divided by its classical influence function. Gradient descent (GD, friction $\gamma\mathbb{I}$ with $\gamma$ the mean eigenvalue of $\mathcal{J}^T\mathcal{J}$), damped Gauss--Newton (GN, $\mathcal{R} = \mathcal{J}^T\mathcal{J} + 10^{-3}\mathbb{I}$) and GN with output mass ($\mathcal{G} = \mathcal{R}$). (a)~Impulse response, the retarded Green function $G_R$: massless, it jumps at $T = 0^+$ to $\mathcal{R}^{-1}$, the damped Gauss--Newton influence for GN and the gradient similarity for GD; with mass it starts at zero. (b)~Step response, $\int_0^TG_R$: the full curve is unrolled differentiation, and every optimizer ends at the classical influence function (dashed). Lines: linear response; markers: finite differences of the nonlinear flows.}
\end{figure}

Reweighting one training example, $\ham\to\ham + e(t)\,[c^{(m)}(\bo_1) - c^{(m)}(\bo_2)]$, applies the force $-e\nabla c^{(m)}$: the response of training to its data is $G_R$, and Eq.~\eqref{green_limits} contains the standard tools of training-data attribution. The full $G_R(T,t')$ is what unrolled differentiation computes~\cite{bae2024training}. The equal-time response, $-e\,\mathcal{R}^{-1}\nabla c^{(m)}$, is the damped Gauss--Newton influence function~\cite{bae2022if,grosse2023studying}, with $M$ the Hessian of the cost on the outputs, and for friction on the parameters alone ($\mathcal{R} = \gamma$) the gradient-similarity score, both read in Ref.~\cite{wei2025final} as approximations of further training; the proximal objective that defines it~\cite{bae2022if} is, with the loss added, one implicit step of the flow~\eqref{damped_natural_gradient}, its Bregman and weight penalties being the friction on the function and on the parameters. The static response at a strict minimum, $-e(\nabla\nabla L)^{-1}\nabla c^{(m)}$, is the classical influence function~\cite{koh2017understanding}, to which unrolled differentiation of stochastic gradient descent converges at a local minimum~\cite{mlodozeniec2025distributional}; it is the same for every friction and mass metric: the friction decides how fast the response builds up, not where it ends. Where the friction acts shapes the Green function on the outputs. For the squared cost and linearized outputs, Gauss--Newton ($\mu,\gamma\to0$, $\mathcal{J}$ of full row rank) gives $\mathcal{J}G_R\mathcal{J}^T = \theta(\tau)\,e^{-\tau/\gamma_F}\,\mathbb{I}/\gamma_F$, a free overdamped particle for every training output, which therefore responds to its own example only; output mass makes each output a damped oscillator; gradient descent gives $\theta(\tau)\,K e^{-K\tau/\gamma}/\gamma$, with cross-talk through the kernel. Figure~\ref{fig_green} shows the three limits. On tanh networks we verified the static and retarded responses at a minimum to $10^{-8}$ and $10^{-6}$, and the diagonal Gauss--Newton response along a nonlinear trajectory to $10^{-7}$.

\paragraph*{Overparameterization as gauge freedom.}
At $\gamma = 0$ the constraint matrix is singular when $D > m$. Its null vectors lie in $\ker\mathcal{J}$ in both copies: these directions, which leave the network function unchanged, are gauge (for softmax outputs also the logit shift). The friction $\gamma$ fixes the gauge, and as $\gamma\to0$ the flow tends to the minimum-norm Gauss--Newton flow $\dot\bx = -\mathcal{J}^+\br/\gamma_F$. For a symmetry of the network with generator $\bm\xi(\bx)$, $\mathcal{J}\bm\xi = 0$, contracting Eq.~\eqref{master_equation} with $\bm\xi$ removes every function-space term, whatever $\mu_F$, $\gamma_F$, $M$ and $c$:
\begin{equation}
\label{charge_law}
\mu\,\bm\xi\cdot\ddot\bx + \gamma\,\bm\xi\cdot\dot\bx = 0.
\end{equation}
The charges therefore obey the laws known for first-order training~\cite{kunin2020neural,tanaka2021noether}: Levenberg--Marquardt with isotropic damping conserves the rescaling invariants of homogeneous units, as gradient flow does. The second-order structure is invisible to the gauge directions.

\paragraph*{A prediction: Gauss--Newton under pipeline delays.}
The output friction couples all layers: its Rayleigh function, $\tfrac{\gamma_F}{2}|\sum_\ell\mathcal{J}_\ell\dot\bx_\ell|^2$ with $\mathcal{J}_\ell$ the columns of layer $\ell$, contains cross-layer terms. Layer-wise (block-diagonal) Gauss--Newton, the exact-block version of Kronecker-factored methods~\cite{martens2015optimizing}, keeps only $\tfrac{\gamma_F}{2}\sum_\ell|\mathcal{J}_\ell\dot\bx_\ell|^2$. The difference matters in pipelined training, where the update of a layer at distance $L - \ell$ from the output is computed $d_\ell$ steps earlier~\cite{yang2019pipemare,kosson2020pipelined}. Linearized, the residual obeys $\br[k+1] = \br[k] - h\sum_\ell\mathcal{K}_\ell\,\br[k-d_\ell]$ with step $h$ and, with $\mathcal{N}_\ell = \mathcal{J}_\ell\mathcal{J}_\ell^T$ the contribution of layer $\ell$ to the tangent kernel, the per-layer kernels
\begin{equation}
\label{layer_kernels}
\mathcal{K}_\ell^{\mathrm{GN}} = \mathcal{N}_\ell\,(\gamma_FK + \gamma)^{-1},\qquad \mathcal{K}_\ell^{\mathrm{lw}} = \mathcal{N}_\ell\,(\gamma_F\mathcal{N}_\ell + \gamma)^{-1}.
\end{equation}
Exact Gauss--Newton spreads every mode over the layers by its share $\mathcal{N}_\ell K^{-1}$ of the kernel; layer-wise Gauss--Newton normalizes each layer by itself. If each layer alone can fit the batch ($\operatorname{rank}\mathcal{J}_\ell = m$), $\mathcal{K}_\ell^{\mathrm{lw}}\to\mathbb{I}/\gamma_F$ as $\gamma\to0$, and the delayed dynamics reduces \emph{exactly} to $m$ copies of the scalar recursion
\begin{equation}
\label{scalar_delay}
r[k+1] = r[k] - \frac{h}{\gamma_F}\sum_\ell r[k-d_\ell],
\end{equation}
independent of the spectrum and of the data. For gradient descent the delays enter weighted by the depth profile of the kernel~\cite{holanda2026training}; layer-wise Gauss--Newton flattens this profile. In exact Gauss--Newton the modes whose kernel sits in the stale, input-side layers feel the longest delays and limit the step. (For a uniform delay $d$, exact Gauss--Newton is stable for $h < \gamma_F\,a_d$, $a_d = 2\sin[\pi/(4d+2)]$~\cite{levin1976note}, and layer-wise Gauss--Newton for $h < \gamma_F\,a_d/L$.) With pipeline delays, layer-wise Gauss--Newton should therefore converge faster than exact Gauss--Newton, the reverse of their order without delays.

\begin{figure}[t]
\includegraphics[width=\columnwidth]{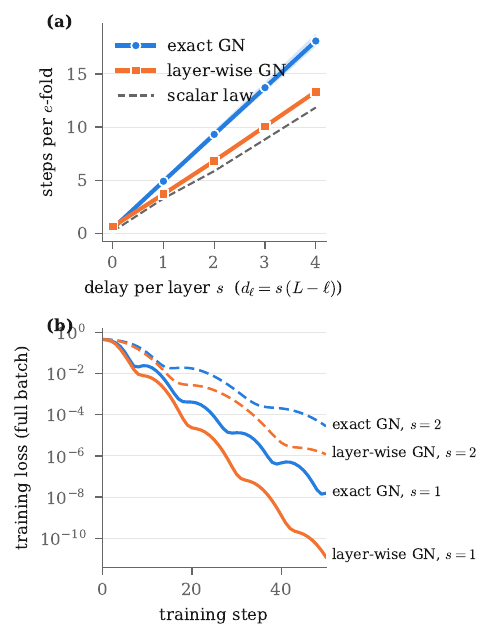}
\caption{\label{fig_pipeline}Exact (blue, circles) and layer-wise (orange, squares) Gauss--Newton under pipeline delays $d_\ell = s(L - \ell)$, on a tanh network with five layers and $D = 13\,121$ parameters, fitted to 64 samples. (a)~Linearized dynamics at initialization: steps per $e$-fold of the residual at the best step size; median and range of three initializations (the bands are narrower than the lines). Dashed: the scalar law~\eqref{scalar_delay}, reached as $\gamma\to0$; the runs use a small $\gamma$, which slows the weakest modes. (b)~Nonlinear full-batch training for 50 steps from one of these initializations, each method at its best step size, for $s = 1$ (solid) and $s = 2$ (dashed).}
\end{figure}

On a tanh network with four layers of rank $m$ and delays $d_\ell = s(L - \ell)$, the critical step of layer-wise Gauss--Newton agrees with Eq.~\eqref{scalar_delay} to four digits for five initializations. On the network of Fig.~\ref{fig_pipeline} the linear rates at $s = 1$ are 3.7--4.2 (layer-wise) against 4.8--5.8 (exact) steps per $e$-fold, while without delays exact Gauss--Newton is faster (0.4--0.6 against 0.6--0.9). In nonlinear full-batch training, after 50 steps at $s = 1$, layer-wise Gauss--Newton reaches a loss of $10^{-11}$ and exact Gauss--Newton $10^{-9}$--$10^{-7}$ (three initializations), and the advantage persists up to $s = 6$. With minibatches the noise floor dominates, and the crossover appears only for $s\geq4$, by about 13\% in the loss.

\paragraph*{Conclusion.}
Gradient-based optimizers differ in where the friction and the mass act, on the parameters or on the network function, while the network enters only as constraints whose Dirac bracket is backpropagation. In the doubled action the second copy is the response field of training: the Dirac bracket of the copies, the inverse Fisher metric, is the equal-time jump of the retarded Green function, whose limits are the influence functions used for training-data attribution. Overparameterization is a gauge freedom fixed by the damping, and the cross-layer terms of the output friction predict the response of second-order methods to pipeline delays. Adaptive methods, as time-dependent mass metrics, and the noise of stochastic training, which would enter the doubled action through terms quadratic in $\bx_-$, are the next steps toward a Hamiltonian description of gradient-based optimization.

\paragraph*{Data availability.}
The code that produces Figs.~\ref{fig_green} and~\ref{fig_pipeline} and the numbers in the text and in the Supplemental Material is openly available~\cite{holanda2026second}. The data are synthetic and are generated by this code.

\begin{acknowledgments}
Portions of this work were carried out with the assistance of Claude (Anthropic), an AI model, used through Claude Code. Under the authors' direction, it helped carry out and verify the derivations, draft and edit the manuscript, and wrote the code for the numerical tests, which produces Figs.~\ref{fig_green} and~\ref{fig_pipeline} and the numbers in the text and in the Supplemental Material. The authors directed this work, checked the derivations and results, and take full responsibility for the content of the paper.
\end{acknowledgments}

\bibliography{references}

\begin{thebibliography}{39}%
\makeatletter
\providecommand \@ifxundefined [1]{%
 \@ifx{#1\undefined}
}%
\providecommand \@ifnum [1]{%
 \ifnum #1\expandafter \@firstoftwo
 \else \expandafter \@secondoftwo
 \fi
}%
\providecommand \@ifx [1]{%
 \ifx #1\expandafter \@firstoftwo
 \else \expandafter \@secondoftwo
 \fi
}%
\providecommand \natexlab [1]{#1}%
\providecommand \enquote  [1]{``#1''}%
\providecommand \bibnamefont  [1]{#1}%
\providecommand \bibfnamefont [1]{#1}%
\providecommand \citenamefont [1]{#1}%
\providecommand \href@noop [0]{\@secondoftwo}%
\providecommand \href [0]{\begingroup \@sanitize@url \@href}%
\providecommand \@href[1]{\@@startlink{#1}\@@href}%
\providecommand \@@href[1]{\endgroup#1\@@endlink}%
\providecommand \@sanitize@url [0]{\catcode `\\12\catcode `\$12\catcode
  `\&12\catcode `\#12\catcode `\^12\catcode `\_12\catcode `\%12\relax}%
\providecommand \@@startlink[1]{}%
\providecommand \@@endlink[0]{}%
\providecommand \url  [0]{\begingroup\@sanitize@url \@url }%
\providecommand \@url [1]{\endgroup\@href {#1}{\urlprefix }}%
\providecommand \urlprefix  [0]{URL }%
\providecommand \Eprint [0]{\href }%
\providecommand \doibase [0]{https://doi.org/}%
\providecommand \selectlanguage [0]{\@gobble}%
\providecommand \bibinfo  [0]{\@secondoftwo}%
\providecommand \bibfield  [0]{\@secondoftwo}%
\providecommand \translation [1]{[#1]}%
\providecommand \BibitemOpen [0]{}%
\providecommand \bibitemStop [0]{}%
\providecommand \bibitemNoStop [0]{.\EOS\space}%
\providecommand \EOS [0]{\spacefactor3000\relax}%
\providecommand \BibitemShut  [1]{\csname bibitem#1\endcsname}%
\let\auto@bib@innerbib\@empty
\bibitem [{\citenamefont {Polyak}(1964)}]{polyak1964some}%
  \BibitemOpen
  \bibfield  {author} {\bibinfo {author} {\bibfnamefont {B.~T.}\ \bibnamefont
  {Polyak}},\ }\bibfield  {title} {\bibinfo {title} {Some methods of speeding
  up the convergence of iteration methods},\ }\href
  {https://doi.org/10.1016/0041-5553(64)90137-5} {\bibfield  {journal}
  {\bibinfo  {journal} {USSR Computational Mathematics and Mathematical
  Physics}\ }\textbf {\bibinfo {volume} {4}},\ \bibinfo {pages} {1} (\bibinfo
  {year} {1964})}\BibitemShut {NoStop}%
\bibitem [{\citenamefont {Levenberg}(1944)}]{levenberg1944method}%
  \BibitemOpen
  \bibfield  {author} {\bibinfo {author} {\bibfnamefont {K.}~\bibnamefont
  {Levenberg}},\ }\bibfield  {title} {\bibinfo {title} {A method for the
  solution of certain non-linear problems in least squares},\ }\href@noop {}
  {\bibfield  {journal} {\bibinfo  {journal} {Quarterly of Applied
  Mathematics}\ }\textbf {\bibinfo {volume} {2}},\ \bibinfo {pages} {164}
  (\bibinfo {year} {1944})}\BibitemShut {NoStop}%
\bibitem [{\citenamefont {Marquardt}(1963)}]{marquardt1963algorithm}%
  \BibitemOpen
  \bibfield  {author} {\bibinfo {author} {\bibfnamefont {D.~W.}\ \bibnamefont
  {Marquardt}},\ }\bibfield  {title} {\bibinfo {title} {An algorithm for
  least-squares estimation of nonlinear parameters},\ }\href@noop {} {\bibfield
   {journal} {\bibinfo  {journal} {Journal of the Society for Industrial and
  Applied Mathematics}\ }\textbf {\bibinfo {volume} {11}},\ \bibinfo {pages}
  {431} (\bibinfo {year} {1963})}\BibitemShut {NoStop}%
\bibitem [{\citenamefont {Amari}(1998)}]{amari1998natural}%
  \BibitemOpen
  \bibfield  {author} {\bibinfo {author} {\bibfnamefont {S.-i.}\ \bibnamefont
  {Amari}},\ }\bibfield  {title} {\bibinfo {title} {Natural gradient works
  efficiently in learning},\ }\href@noop {} {\bibfield  {journal} {\bibinfo
  {journal} {Neural Computation}\ }\textbf {\bibinfo {volume} {10}},\ \bibinfo
  {pages} {251} (\bibinfo {year} {1998})}\BibitemShut {NoStop}%
\bibitem [{\citenamefont {Martens}\ and\ \citenamefont
  {Grosse}(2015)}]{martens2015optimizing}%
  \BibitemOpen
  \bibfield  {author} {\bibinfo {author} {\bibfnamefont {J.}~\bibnamefont
  {Martens}}\ and\ \bibinfo {author} {\bibfnamefont {R.}~\bibnamefont
  {Grosse}},\ }\href@noop {} {\bibinfo {title} {Optimizing neural networks with
  {Kronecker}-factored approximate curvature}} (\bibinfo {year} {2015}),\
  \Eprint {https://arxiv.org/abs/1503.05671} {arXiv:1503.05671} \BibitemShut
  {NoStop}%
\bibitem [{\citenamefont {Wibisono}\ \emph {et~al.}(2016)\citenamefont
  {Wibisono}, \citenamefont {Wilson},\ and\ \citenamefont
  {Jordan}}]{wibisono2016variational}%
  \BibitemOpen
  \bibfield  {author} {\bibinfo {author} {\bibfnamefont {A.}~\bibnamefont
  {Wibisono}}, \bibinfo {author} {\bibfnamefont {A.~C.}\ \bibnamefont
  {Wilson}},\ and\ \bibinfo {author} {\bibfnamefont {M.~I.}\ \bibnamefont
  {Jordan}},\ }\bibfield  {title} {\bibinfo {title} {A variational perspective
  on accelerated methods in optimization},\ }\href@noop {} {\bibfield
  {journal} {\bibinfo  {journal} {proceedings of the National Academy of
  Sciences}\ }\textbf {\bibinfo {volume} {113}},\ \bibinfo {pages} {E7351}
  (\bibinfo {year} {2016})}\BibitemShut {NoStop}%
\bibitem [{\citenamefont {Betancourt}\ \emph {et~al.}(2018)\citenamefont
  {Betancourt}, \citenamefont {Jordan},\ and\ \citenamefont
  {Wilson}}]{betancourt2018symplectic}%
  \BibitemOpen
  \bibfield  {author} {\bibinfo {author} {\bibfnamefont {M.}~\bibnamefont
  {Betancourt}}, \bibinfo {author} {\bibfnamefont {M.~I.}\ \bibnamefont
  {Jordan}},\ and\ \bibinfo {author} {\bibfnamefont {A.~C.}\ \bibnamefont
  {Wilson}},\ }\bibfield  {title} {\bibinfo {title} {On symplectic
  optimization},\ }\href@noop {} {\bibfield  {journal} {\bibinfo  {journal}
  {arXiv preprint arXiv:1802.03653}\ } (\bibinfo {year} {2018})}\BibitemShut
  {NoStop}%
\bibitem [{\citenamefont {Fran{\c{c}}a}\ \emph {et~al.}(2020)\citenamefont
  {Fran{\c{c}}a}, \citenamefont {Sulam}, \citenamefont {Robinson},\ and\
  \citenamefont {Vidal}}]{franca2020conformal}%
  \BibitemOpen
  \bibfield  {author} {\bibinfo {author} {\bibfnamefont {G.}~\bibnamefont
  {Fran{\c{c}}a}}, \bibinfo {author} {\bibfnamefont {J.}~\bibnamefont {Sulam}},
  \bibinfo {author} {\bibfnamefont {D.~P.}\ \bibnamefont {Robinson}},\ and\
  \bibinfo {author} {\bibfnamefont {R.}~\bibnamefont {Vidal}},\ }\bibfield
  {title} {\bibinfo {title} {Conformal symplectic and relativistic
  optimization},\ }in\ \href@noop {} {\emph {\bibinfo {booktitle} {Advances in
  Neural Information Processing Systems}}},\ Vol.~\bibinfo {volume} {33}\
  (\bibinfo {year} {2020})\BibitemShut {NoStop}%
\bibitem [{\citenamefont {Martens}(2014)}]{martens2014new}%
  \BibitemOpen
  \bibfield  {author} {\bibinfo {author} {\bibfnamefont {J.}~\bibnamefont
  {Martens}},\ }\href@noop {} {\bibinfo {title} {New insights and perspectives
  on the natural gradient method}} (\bibinfo {year} {2014}),\ \Eprint
  {https://arxiv.org/abs/1412.1193} {arXiv:1412.1193} \BibitemShut {NoStop}%
\bibitem [{\citenamefont {Holanda}\ and\ \citenamefont
  {Cunha}(2026{\natexlab{a}})}]{holanda2026backpropagation}%
  \BibitemOpen
  \bibfield  {author} {\bibinfo {author} {\bibfnamefont {N.~L.}\ \bibnamefont
  {Holanda}}\ and\ \bibinfo {author} {\bibfnamefont {I.~E.}\ \bibnamefont
  {Cunha}},\ }\href@noop {} {\bibinfo {title} {Backpropagation as
  {Dirac}-bracket dynamics of dissipative training}} (\bibinfo {year}
  {2026}{\natexlab{a}}),\ \bibinfo {note} {submitted to Physical Review E},\
  \Eprint {https://arxiv.org/abs/2611.34479} {arXiv:2611.34479 [math-ph]}
  \BibitemShut {NoStop}%
\bibitem [{\citenamefont {Bateman}(1931)}]{bateman1931dissipative}%
  \BibitemOpen
  \bibfield  {author} {\bibinfo {author} {\bibfnamefont {H.}~\bibnamefont
  {Bateman}},\ }\bibfield  {title} {\bibinfo {title} {On dissipative systems
  and related variational principles},\ }\href@noop {} {\bibfield  {journal}
  {\bibinfo  {journal} {Physical Review}\ }\textbf {\bibinfo {volume} {38}},\
  \bibinfo {pages} {815} (\bibinfo {year} {1931})}\BibitemShut {NoStop}%
\bibitem [{\citenamefont {Galley}(2013)}]{galley2013classical}%
  \BibitemOpen
  \bibfield  {author} {\bibinfo {author} {\bibfnamefont {C.~R.}\ \bibnamefont
  {Galley}},\ }\bibfield  {title} {\bibinfo {title} {Classical mechanics of
  nonconservative systems},\ }\href@noop {} {\bibfield  {journal} {\bibinfo
  {journal} {Physical review letters}\ }\textbf {\bibinfo {volume} {110}},\
  \bibinfo {pages} {174301} (\bibinfo {year} {2013})}\BibitemShut {NoStop}%
\bibitem [{\citenamefont {Galley}\ \emph {et~al.}(2014)\citenamefont {Galley},
  \citenamefont {Tsang},\ and\ \citenamefont {Stein}}]{galley2014principle}%
  \BibitemOpen
  \bibfield  {author} {\bibinfo {author} {\bibfnamefont {C.~R.}\ \bibnamefont
  {Galley}}, \bibinfo {author} {\bibfnamefont {D.}~\bibnamefont {Tsang}},\ and\
  \bibinfo {author} {\bibfnamefont {L.~C.}\ \bibnamefont {Stein}},\ }\bibfield
  {title} {\bibinfo {title} {The principle of stationary nonconservative action
  for classical mechanics and field theories},\ }\href@noop {} {\bibfield
  {journal} {\bibinfo  {journal} {arXiv preprint arXiv:1412.3082}\ } (\bibinfo
  {year} {2014})}\BibitemShut {NoStop}%
\bibitem [{\citenamefont {Dirac}(1950)}]{dirac1950generalized}%
  \BibitemOpen
  \bibfield  {author} {\bibinfo {author} {\bibfnamefont {P.~A.~M.}\
  \bibnamefont {Dirac}},\ }\bibfield  {title} {\bibinfo {title} {Generalized
  hamiltonian dynamics},\ }\href@noop {} {\bibfield  {journal} {\bibinfo
  {journal} {Canadian journal of mathematics}\ }\textbf {\bibinfo {volume}
  {2}},\ \bibinfo {pages} {129} (\bibinfo {year} {1950})}\BibitemShut {NoStop}%
\bibitem [{\citenamefont {Koh}\ and\ \citenamefont
  {Liang}(2017)}]{koh2017understanding}%
  \BibitemOpen
  \bibfield  {author} {\bibinfo {author} {\bibfnamefont {P.~W.}\ \bibnamefont
  {Koh}}\ and\ \bibinfo {author} {\bibfnamefont {P.}~\bibnamefont {Liang}},\
  }\href@noop {} {\bibinfo {title} {Understanding black-box predictions via
  influence functions}} (\bibinfo {year} {2017}),\ \Eprint
  {https://arxiv.org/abs/1703.04730} {arXiv:1703.04730} \BibitemShut {NoStop}%
\bibitem [{\citenamefont {Bae}\ \emph {et~al.}(2022)\citenamefont {Bae},
  \citenamefont {Ng}, \citenamefont {Lo}, \citenamefont {Ghassemi},\ and\
  \citenamefont {Grosse}}]{bae2022if}%
  \BibitemOpen
  \bibfield  {author} {\bibinfo {author} {\bibfnamefont {J.}~\bibnamefont
  {Bae}}, \bibinfo {author} {\bibfnamefont {N.}~\bibnamefont {Ng}}, \bibinfo
  {author} {\bibfnamefont {A.}~\bibnamefont {Lo}}, \bibinfo {author}
  {\bibfnamefont {M.}~\bibnamefont {Ghassemi}},\ and\ \bibinfo {author}
  {\bibfnamefont {R.}~\bibnamefont {Grosse}},\ }\href@noop {} {\bibinfo {title}
  {If influence functions are the answer, then what is the question?}}
  (\bibinfo {year} {2022}),\ \Eprint {https://arxiv.org/abs/2209.05364}
  {arXiv:2209.05364} \BibitemShut {NoStop}%
\bibitem [{\citenamefont {Grosse}\ \emph {et~al.}(2023)\citenamefont {Grosse},
  \citenamefont {Bae}, \citenamefont {Anil}, \citenamefont {Elhage},
  \citenamefont {Tamkin}, \citenamefont {Tajdini}, \citenamefont {Steiner},
  \citenamefont {Li}, \citenamefont {Durmus}, \citenamefont {Perez},
  \citenamefont {Hubinger}, \citenamefont {Luko{\v{s}}i{\=u}t{\.e}},
  \citenamefont {Nguyen}, \citenamefont {Joseph}, \citenamefont {McCandlish},
  \citenamefont {Kaplan},\ and\ \citenamefont {Bowman}}]{grosse2023studying}%
  \BibitemOpen
  \bibfield  {author} {\bibinfo {author} {\bibfnamefont {R.}~\bibnamefont
  {Grosse}}, \bibinfo {author} {\bibfnamefont {J.}~\bibnamefont {Bae}},
  \bibinfo {author} {\bibfnamefont {C.}~\bibnamefont {Anil}}, \bibinfo {author}
  {\bibfnamefont {N.}~\bibnamefont {Elhage}}, \bibinfo {author} {\bibfnamefont
  {A.}~\bibnamefont {Tamkin}}, \bibinfo {author} {\bibfnamefont
  {A.}~\bibnamefont {Tajdini}}, \bibinfo {author} {\bibfnamefont
  {B.}~\bibnamefont {Steiner}}, \bibinfo {author} {\bibfnamefont
  {D.}~\bibnamefont {Li}}, \bibinfo {author} {\bibfnamefont {E.}~\bibnamefont
  {Durmus}}, \bibinfo {author} {\bibfnamefont {E.}~\bibnamefont {Perez}},
  \bibinfo {author} {\bibfnamefont {E.}~\bibnamefont {Hubinger}}, \bibinfo
  {author} {\bibfnamefont {K.}~\bibnamefont {Luko{\v{s}}i{\=u}t{\.e}}},
  \bibinfo {author} {\bibfnamefont {K.}~\bibnamefont {Nguyen}}, \bibinfo
  {author} {\bibfnamefont {N.}~\bibnamefont {Joseph}}, \bibinfo {author}
  {\bibfnamefont {S.}~\bibnamefont {McCandlish}}, \bibinfo {author}
  {\bibfnamefont {J.}~\bibnamefont {Kaplan}},\ and\ \bibinfo {author}
  {\bibfnamefont {S.~R.}\ \bibnamefont {Bowman}},\ }\href@noop {} {\bibinfo
  {title} {Studying large language model generalization with influence
  functions}} (\bibinfo {year} {2023}),\ \Eprint
  {https://arxiv.org/abs/2308.03296} {arXiv:2308.03296} \BibitemShut {NoStop}%
\bibitem [{\citenamefont {Bae}\ \emph {et~al.}(2024)\citenamefont {Bae},
  \citenamefont {Lin}, \citenamefont {Lorraine},\ and\ \citenamefont
  {Grosse}}]{bae2024training}%
  \BibitemOpen
  \bibfield  {author} {\bibinfo {author} {\bibfnamefont {J.}~\bibnamefont
  {Bae}}, \bibinfo {author} {\bibfnamefont {W.}~\bibnamefont {Lin}}, \bibinfo
  {author} {\bibfnamefont {J.}~\bibnamefont {Lorraine}},\ and\ \bibinfo
  {author} {\bibfnamefont {R.}~\bibnamefont {Grosse}},\ }\href@noop {}
  {\bibinfo {title} {Training data attribution via approximate unrolled
  differentiation}} (\bibinfo {year} {2024}),\ \Eprint
  {https://arxiv.org/abs/2405.12186} {arXiv:2405.12186} \BibitemShut {NoStop}%
\bibitem [{Note1()}]{Note1}%
  \BibitemOpen
  \bibinfo {note} {See Supplemental Material for the derivations.}\BibitemShut
  {Stop}%
\bibitem [{\citenamefont {Jacot}\ \emph {et~al.}(2018)\citenamefont {Jacot},
  \citenamefont {Gabriel},\ and\ \citenamefont {Hongler}}]{jacot2018neural}%
  \BibitemOpen
  \bibfield  {author} {\bibinfo {author} {\bibfnamefont {A.}~\bibnamefont
  {Jacot}}, \bibinfo {author} {\bibfnamefont {F.}~\bibnamefont {Gabriel}},\
  and\ \bibinfo {author} {\bibfnamefont {C.}~\bibnamefont {Hongler}},\
  }\bibfield  {title} {\bibinfo {title} {Neural tangent kernel: Convergence and
  generalization in neural networks},\ }in\ \href@noop {} {\emph {\bibinfo
  {booktitle} {Advances in Neural Information Processing Systems}}},\
  Vol.~\bibinfo {volume} {31}\ (\bibinfo {year} {2018})\BibitemShut {NoStop}%
\bibitem [{\citenamefont {Zhang}\ \emph {et~al.}(2019)\citenamefont {Zhang},
  \citenamefont {Martens},\ and\ \citenamefont {Grosse}}]{zhang2019fast}%
  \BibitemOpen
  \bibfield  {author} {\bibinfo {author} {\bibfnamefont {G.}~\bibnamefont
  {Zhang}}, \bibinfo {author} {\bibfnamefont {J.}~\bibnamefont {Martens}},\
  and\ \bibinfo {author} {\bibfnamefont {R.}~\bibnamefont {Grosse}},\
  }\href@noop {} {\bibinfo {title} {Fast convergence of natural gradient
  descent for overparameterized neural networks}} (\bibinfo {year} {2019}),\
  \Eprint {https://arxiv.org/abs/1905.10961} {arXiv:1905.10961} \BibitemShut
  {NoStop}%
\bibitem [{\citenamefont {Karakida}\ and\ \citenamefont
  {Osawa}(2020)}]{karakida2020understanding}%
  \BibitemOpen
  \bibfield  {author} {\bibinfo {author} {\bibfnamefont {R.}~\bibnamefont
  {Karakida}}\ and\ \bibinfo {author} {\bibfnamefont {K.}~\bibnamefont
  {Osawa}},\ }\href@noop {} {\bibinfo {title} {Understanding approximate
  {Fisher} information for fast convergence of natural gradient descent in wide
  neural networks}} (\bibinfo {year} {2020}),\ \Eprint
  {https://arxiv.org/abs/2010.00879} {arXiv:2010.00879} \BibitemShut {NoStop}%
\bibitem [{\citenamefont {Transtrum}\ and\ \citenamefont
  {Sethna}(2012)}]{transtrum2012geodesic}%
  \BibitemOpen
  \bibfield  {author} {\bibinfo {author} {\bibfnamefont {M.~K.}\ \bibnamefont
  {Transtrum}}\ and\ \bibinfo {author} {\bibfnamefont {J.~P.}\ \bibnamefont
  {Sethna}},\ }\href@noop {} {\bibinfo {title} {Geodesic acceleration and the
  small-curvature approximation for nonlinear least squares}} (\bibinfo {year}
  {2012}),\ \Eprint {https://arxiv.org/abs/1207.4999} {arXiv:1207.4999}
  \BibitemShut {NoStop}%
\bibitem [{\citenamefont {Nouy}\ and\ \citenamefont
  {Somacal}(2026)}]{nouy2026natural}%
  \BibitemOpen
  \bibfield  {author} {\bibinfo {author} {\bibfnamefont {A.}~\bibnamefont
  {Nouy}}\ and\ \bibinfo {author} {\bibfnamefont {A.}~\bibnamefont {Somacal}},\
  }\href@noop {} {\bibinfo {title} {Natural gradient descent with momentum}}
  (\bibinfo {year} {2026}),\ \Eprint {https://arxiv.org/abs/2604.15554}
  {arXiv:2604.15554} \BibitemShut {NoStop}%
\bibitem [{\citenamefont {Martin}\ \emph {et~al.}(1973)\citenamefont {Martin},
  \citenamefont {Siggia},\ and\ \citenamefont {Rose}}]{martin1973statistical}%
  \BibitemOpen
  \bibfield  {author} {\bibinfo {author} {\bibfnamefont {P.~C.}\ \bibnamefont
  {Martin}}, \bibinfo {author} {\bibfnamefont {E.~D.}\ \bibnamefont {Siggia}},\
  and\ \bibinfo {author} {\bibfnamefont {H.~A.}\ \bibnamefont {Rose}},\
  }\bibfield  {title} {\bibinfo {title} {Statistical dynamics of classical
  systems},\ }\href {https://doi.org/10.1103/PhysRevA.8.423} {\bibfield
  {journal} {\bibinfo  {journal} {Physical Review A}\ }\textbf {\bibinfo
  {volume} {8}},\ \bibinfo {pages} {423} (\bibinfo {year} {1973})}\BibitemShut
  {NoStop}%
\bibitem [{\citenamefont {Gozzi}\ \emph {et~al.}(1989)\citenamefont {Gozzi},
  \citenamefont {Reuter},\ and\ \citenamefont {Thacker}}]{gozzi1989hidden}%
  \BibitemOpen
  \bibfield  {author} {\bibinfo {author} {\bibfnamefont {E.}~\bibnamefont
  {Gozzi}}, \bibinfo {author} {\bibfnamefont {M.}~\bibnamefont {Reuter}},\ and\
  \bibinfo {author} {\bibfnamefont {W.~D.}\ \bibnamefont {Thacker}},\
  }\bibfield  {title} {\bibinfo {title} {Hidden {BRS} invariance in classical
  mechanics. {II}},\ }\href {https://doi.org/10.1103/physrevd.40.3363}
  {\bibfield  {journal} {\bibinfo  {journal} {Physical Review D}\ }\textbf
  {\bibinfo {volume} {40}},\ \bibinfo {pages} {3363} (\bibinfo {year}
  {1989})}\BibitemShut {NoStop}%
\bibitem [{\citenamefont {Kamenev}\ and\ \citenamefont
  {Levchenko}(2009)}]{kamenev2009keldysh}%
  \BibitemOpen
  \bibfield  {author} {\bibinfo {author} {\bibfnamefont {A.}~\bibnamefont
  {Kamenev}}\ and\ \bibinfo {author} {\bibfnamefont {A.}~\bibnamefont
  {Levchenko}},\ }\bibfield  {title} {\bibinfo {title} {Keldysh technique and
  non-linear $\sigma$-model: basic principles and applications},\ }\href
  {https://doi.org/10.1080/00018730902850504} {\bibfield  {journal} {\bibinfo
  {journal} {Advances in Physics}\ }\textbf {\bibinfo {volume} {58}},\ \bibinfo
  {pages} {197} (\bibinfo {year} {2009})},\ \Eprint
  {https://arxiv.org/abs/0901.3586} {arXiv:0901.3586} \BibitemShut {NoStop}%
\bibitem [{\citenamefont {Bordelon}\ and\ \citenamefont
  {Pehlevan}(2022)}]{bordelon2022self}%
  \BibitemOpen
  \bibfield  {author} {\bibinfo {author} {\bibfnamefont {B.}~\bibnamefont
  {Bordelon}}\ and\ \bibinfo {author} {\bibfnamefont {C.}~\bibnamefont
  {Pehlevan}},\ }\href@noop {} {\bibinfo {title} {Self-consistent dynamical
  field theory of kernel evolution in wide neural networks}} (\bibinfo {year}
  {2022}),\ \Eprint {https://arxiv.org/abs/2205.09653} {arXiv:2205.09653}
  \BibitemShut {NoStop}%
\bibitem [{\citenamefont {Peierls}(1952)}]{peierls1952commutation}%
  \BibitemOpen
  \bibfield  {author} {\bibinfo {author} {\bibfnamefont {R.~E.}\ \bibnamefont
  {Peierls}},\ }\bibfield  {title} {\bibinfo {title} {The commutation laws of
  relativistic field theory},\ }\href {https://doi.org/10.1098/rspa.1952.0158}
  {\bibfield  {journal} {\bibinfo  {journal} {Proceedings of the Royal Society
  of London. Series A. Mathematical and Physical Sciences}\ }\textbf {\bibinfo
  {volume} {214}},\ \bibinfo {pages} {143} (\bibinfo {year}
  {1952})}\BibitemShut {NoStop}%
\bibitem [{\citenamefont {Bimonte}\ \emph {et~al.}(2003)\citenamefont
  {Bimonte}, \citenamefont {Esposito}, \citenamefont {Marmo},\ and\
  \citenamefont {Stornaiolo}}]{bimonte2003peierls}%
  \BibitemOpen
  \bibfield  {author} {\bibinfo {author} {\bibfnamefont {G.}~\bibnamefont
  {Bimonte}}, \bibinfo {author} {\bibfnamefont {G.}~\bibnamefont {Esposito}},
  \bibinfo {author} {\bibfnamefont {G.}~\bibnamefont {Marmo}},\ and\ \bibinfo
  {author} {\bibfnamefont {C.}~\bibnamefont {Stornaiolo}},\ }\href@noop {}
  {\bibinfo {title} {Peierls brackets: from field theory to dissipative
  systems}} (\bibinfo {year} {2003}),\ \Eprint
  {https://arxiv.org/abs/hep-th/0307090} {arXiv:hep-th/0307090} \BibitemShut
  {NoStop}%
\bibitem [{\citenamefont {Wei}\ \emph {et~al.}(2025)\citenamefont {Wei},
  \citenamefont {Padhi}, \citenamefont {Ghosh}, \citenamefont {Dhurandhar},
  \citenamefont {Natesan~Ramamurthy},\ and\ \citenamefont
  {Chang}}]{wei2025final}%
  \BibitemOpen
  \bibfield  {author} {\bibinfo {author} {\bibfnamefont {D.}~\bibnamefont
  {Wei}}, \bibinfo {author} {\bibfnamefont {I.}~\bibnamefont {Padhi}}, \bibinfo
  {author} {\bibfnamefont {S.}~\bibnamefont {Ghosh}}, \bibinfo {author}
  {\bibfnamefont {A.}~\bibnamefont {Dhurandhar}}, \bibinfo {author}
  {\bibfnamefont {K.}~\bibnamefont {Natesan~Ramamurthy}},\ and\ \bibinfo
  {author} {\bibfnamefont {M.}~\bibnamefont {Chang}},\ }\bibfield  {title}
  {\bibinfo {title} {Final-model-only data attribution with a unifying view of
  gradient-based methods},\ }in\ \href@noop {} {\emph {\bibinfo {booktitle}
  {Advances in Neural Information Processing Systems}}}\ (\bibinfo {year}
  {2025})\ \Eprint {https://arxiv.org/abs/2412.03906} {arXiv:2412.03906}
  \BibitemShut {NoStop}%
\bibitem [{\citenamefont {Mlodozeniec}\ \emph {et~al.}(2025)\citenamefont
  {Mlodozeniec}, \citenamefont {Reid}, \citenamefont {Power}, \citenamefont
  {Krueger}, \citenamefont {Erdogdu}, \citenamefont {Turner},\ and\
  \citenamefont {Grosse}}]{mlodozeniec2025distributional}%
  \BibitemOpen
  \bibfield  {author} {\bibinfo {author} {\bibfnamefont {B.}~\bibnamefont
  {Mlodozeniec}}, \bibinfo {author} {\bibfnamefont {I.}~\bibnamefont {Reid}},
  \bibinfo {author} {\bibfnamefont {S.}~\bibnamefont {Power}}, \bibinfo
  {author} {\bibfnamefont {D.~S.}\ \bibnamefont {Krueger}}, \bibinfo {author}
  {\bibfnamefont {M.~A.}\ \bibnamefont {Erdogdu}}, \bibinfo {author}
  {\bibfnamefont {R.~E.}\ \bibnamefont {Turner}},\ and\ \bibinfo {author}
  {\bibfnamefont {R.~B.}\ \bibnamefont {Grosse}},\ }\href@noop {} {\bibinfo
  {title} {Distributional training data attribution: What do influence
  functions sample?}} (\bibinfo {year} {2025}),\ \Eprint
  {https://arxiv.org/abs/2506.12965} {arXiv:2506.12965} \BibitemShut {NoStop}%
\bibitem [{\citenamefont {Kunin}\ \emph {et~al.}(2020)\citenamefont {Kunin},
  \citenamefont {Sagastuy-Brena}, \citenamefont {Ganguli}, \citenamefont
  {Yamins},\ and\ \citenamefont {Tanaka}}]{kunin2020neural}%
  \BibitemOpen
  \bibfield  {author} {\bibinfo {author} {\bibfnamefont {D.}~\bibnamefont
  {Kunin}}, \bibinfo {author} {\bibfnamefont {J.}~\bibnamefont
  {Sagastuy-Brena}}, \bibinfo {author} {\bibfnamefont {S.}~\bibnamefont
  {Ganguli}}, \bibinfo {author} {\bibfnamefont {D.~L.}\ \bibnamefont
  {Yamins}},\ and\ \bibinfo {author} {\bibfnamefont {H.}~\bibnamefont
  {Tanaka}},\ }\bibfield  {title} {\bibinfo {title} {Neural mechanics: Symmetry
  and broken conservation laws in deep learning dynamics},\ }\href@noop {}
  {\bibfield  {journal} {\bibinfo  {journal} {arXiv preprint arXiv:2012.04728}\
  } (\bibinfo {year} {2020})}\BibitemShut {NoStop}%
\bibitem [{\citenamefont {Tanaka}\ and\ \citenamefont
  {Kunin}(2021)}]{tanaka2021noether}%
  \BibitemOpen
  \bibfield  {author} {\bibinfo {author} {\bibfnamefont {H.}~\bibnamefont
  {Tanaka}}\ and\ \bibinfo {author} {\bibfnamefont {D.}~\bibnamefont {Kunin}},\
  }\bibfield  {title} {\bibinfo {title} {Noether's learning dynamics: Role of
  symmetry breaking in neural networks},\ }in\ \href@noop {} {\emph {\bibinfo
  {booktitle} {Advances in Neural Information Processing Systems}}},\
  Vol.~\bibinfo {volume} {34}\ (\bibinfo {year} {2021})\BibitemShut {NoStop}%
\bibitem [{\citenamefont {Yang}\ \emph {et~al.}(2019)\citenamefont {Yang},
  \citenamefont {Zhang}, \citenamefont {Li}, \citenamefont {R{\'e}},
  \citenamefont {Aberger},\ and\ \citenamefont {De~Sa}}]{yang2019pipemare}%
  \BibitemOpen
  \bibfield  {author} {\bibinfo {author} {\bibfnamefont {B.}~\bibnamefont
  {Yang}}, \bibinfo {author} {\bibfnamefont {J.}~\bibnamefont {Zhang}},
  \bibinfo {author} {\bibfnamefont {J.}~\bibnamefont {Li}}, \bibinfo {author}
  {\bibfnamefont {C.}~\bibnamefont {R{\'e}}}, \bibinfo {author} {\bibfnamefont
  {C.~R.}\ \bibnamefont {Aberger}},\ and\ \bibinfo {author} {\bibfnamefont
  {C.}~\bibnamefont {De~Sa}},\ }\href@noop {} {\bibinfo {title} {{PipeMare}:
  Asynchronous pipeline parallel {DNN} training}} (\bibinfo {year} {2019}),\
  \Eprint {https://arxiv.org/abs/1910.05124} {arXiv:1910.05124} \BibitemShut
  {NoStop}%
\bibitem [{\citenamefont {Kosson}\ \emph {et~al.}(2020)\citenamefont {Kosson},
  \citenamefont {Chiley}, \citenamefont {Venigalla}, \citenamefont {Hestness},\
  and\ \citenamefont {K{\"o}ster}}]{kosson2020pipelined}%
  \BibitemOpen
  \bibfield  {author} {\bibinfo {author} {\bibfnamefont {A.}~\bibnamefont
  {Kosson}}, \bibinfo {author} {\bibfnamefont {V.}~\bibnamefont {Chiley}},
  \bibinfo {author} {\bibfnamefont {A.}~\bibnamefont {Venigalla}}, \bibinfo
  {author} {\bibfnamefont {J.}~\bibnamefont {Hestness}},\ and\ \bibinfo
  {author} {\bibfnamefont {U.}~\bibnamefont {K{\"o}ster}},\ }\href@noop {}
  {\bibinfo {title} {Pipelined backpropagation at scale: Training large models
  without batches}} (\bibinfo {year} {2020}),\ \Eprint
  {https://arxiv.org/abs/2003.11666} {arXiv:2003.11666} \BibitemShut {NoStop}%
\bibitem [{\citenamefont {Holanda}\ and\ \citenamefont
  {Cunha}(2026{\natexlab{b}})}]{holanda2026training}%
  \BibitemOpen
  \bibfield  {author} {\bibinfo {author} {\bibfnamefont {N.~L.}\ \bibnamefont
  {Holanda}}\ and\ \bibinfo {author} {\bibfnamefont {I.~E.}\ \bibnamefont
  {Cunha}},\ }\href@noop {} {\bibinfo {title} {Training time and depth as a
  $1+1$ field theory of learning}} (\bibinfo {year} {2026}{\natexlab{b}}),\
  \Eprint {https://arxiv.org/abs/2611.40219} {arXiv:2611.40219 [cs.LG]}
  \BibitemShut {NoStop}%
\bibitem [{\citenamefont {Levin}\ and\ \citenamefont
  {May}(1976)}]{levin1976note}%
  \BibitemOpen
  \bibfield  {author} {\bibinfo {author} {\bibfnamefont {S.}~\bibnamefont
  {Levin}}\ and\ \bibinfo {author} {\bibfnamefont {R.}~\bibnamefont {May}},\
  }\bibfield  {title} {\bibinfo {title} {A note on difference-delay
  equations},\ }\href {https://doi.org/10.1016/0040-5809(76)90043-5} {\bibfield
   {journal} {\bibinfo  {journal} {Theoretical Population Biology}\ }\textbf
  {\bibinfo {volume} {9}},\ \bibinfo {pages} {178} (\bibinfo {year}
  {1976})}\BibitemShut {NoStop}%
\bibitem [{\citenamefont {Holanda}\ and\ \citenamefont
  {Cunha}(2026{\natexlab{c}})}]{holanda2026second}%
  \BibitemOpen
  \bibfield  {author} {\bibinfo {author} {\bibfnamefont {N.~L.}\ \bibnamefont
  {Holanda}}\ and\ \bibinfo {author} {\bibfnamefont {I.~E.}\ \bibnamefont
  {Cunha}},\ }\href@noop {} {\bibinfo {title} {{second-order-optimizers-code}:
  numerical tests for ``{Hamiltonian mechanics of second-order optimizers and
  the Green function of training-data attribution}''}},\ \bibinfo
  {howpublished}
  {\url{https://github.com/linneuholanda/second-order-optimizers-code}}
  (\bibinfo {year} {2026}{\natexlab{c}})\BibitemShut {NoStop}%
\end{thebibliography}%

\clearpage
\onecolumngrid
\setcounter{equation}{0}\setcounter{figure}{0}\setcounter{table}{0}\setcounter{section}{0}
\renewcommand{\theequation}{S\arabic{equation}}\renewcommand{\theHequation}{S\arabic{equation}}
\renewcommand{\thefigure}{S\arabic{figure}}\renewcommand{\theHfigure}{S\arabic{figure}}
\renewcommand{\thetable}{S\arabic{table}}\renewcommand{\theHtable}{S\arabic{table}}
\renewcommand{\thesection}{S\arabic{section}}\renewcommand{\theHsection}{S\arabic{section}}
\setcounter{secnumdepth}{1}
\newcommand{\Leq}[1]{Eq.~(\ref{#1}) of the Letter}
\begin{center}
{\large\bfseries Supplemental Material for ``Hamiltonian mechanics of second-order optimizers and the Green function of training-data attribution''}\\[6pt]
N. L. Holanda and I. E. Cunha
\end{center}
\vspace{6pt}

\section{Setting and notation}
\label{s_setting}

The notation is that of the Letter and of Ref.~\cite{holanda2026backpropagation}. The parameters are $\bx\in\mathbb{R}^D$; the network outputs on the training data, all samples stacked, are $\bo = \mathbf{h}_L(\bx)\in\mathbb{R}^m$, with Jacobian $\mathcal{J} = \partial\bo/\partial\bx$; $c(\bo)$ is the cost and $L(\bx) = c(\bo(\bx))$ the loss. The variables are doubled into copies $i = 1, 2$, and $\PL$ denotes equality in the physical limit $\bx_1 = \bx_2 = \bx$, taken after all variations. $M(\bo)$ is a symmetric output metric, $\mu_F$ and $\gamma_F$ are the mass and friction on the outputs, and $\mu$ and $\gamma$ the mass and friction on the parameters. Canonical brackets are $\Gamma(x^a, p_b) = \delta^a_b$; $\Delta$ is the Dirac bracket. We write
\begin{equation}
\label{metrics}
\mathcal{R} = \gamma_F\,\mathcal{J}^TM\mathcal{J} + \gamma\,\mathbb{I},\qquad \mathcal{G}_i = \mu\,\mathbb{I} + \mu_F\,\mathcal{J}_i^TM(\bo_i)\mathcal{J}_i,
\end{equation}
for the friction metric and the kinetic metric of copy $i$ ($\mathcal{G}_1 \PL \mathcal{G}_2 \equiv \mathcal{G}$), and $(\partial^2\bo)[\mathbf{u},\mathbf{v}]$ for the second derivative of the network along $\mathbf{u}$ and $\mathbf{v}$.

\section{Equations of motion}
\label{s_eom}

\paragraph*{Master equation.} We vary the Lagrangian~(\ref{doubled_lagrangian}) of the Letter, with the Galley friction~(\ref{galley_friction}), with respect to $\bx_1$; the outputs are functions of the parameters, $\bo_i = \bo(\bx_i)$, so that $\dot\bo_i = \mathcal{J}_i\dot\bx_i$. The parameter terms give $\mu\ddot\bx_1 + \gamma\dot\bx_2\PL \mu\ddot\bx + \gamma\dot\bx$ (the Bateman term contributes $\tfrac{\gamma}{2}\dot\bx_2$ through $\partial\lagr/\partial\dot\bx_1$ and again through $-\partial\lagr/\partial\bx_1$). The cost gives $\mathcal{J}^T\nabla c$. In the Galley term,
\begin{equation}
\frac{\partial\lagr_F}{\partial\dot\bx_1} = -\tfrac{\gamma_F}{2}\,\mathcal{J}_1^TM(\bo_+)(\bo_1 - \bo_2)\PL 0,\qquad
-\frac{\partial\lagr_F}{\partial\bx_1}\PL \gamma_F\,\mathcal{J}^TM\dot\bo,
\end{equation}
because every term in which $\bo_1 - \bo_2$ or its time derivative survives the variation vanishes in the physical limit. For the kinetic term of the outputs, $T_1 = \tfrac{\mu_F}{2}\dot\bo_1\cdot M(\bo_1)\dot\bo_1$,
\begin{equation}
\frac{d}{dt}\frac{\partial T_1}{\partial\dot\bx_1} - \frac{\partial T_1}{\partial\bx_1}
= \mu_F\mathcal{J}^T\big[M\ddot\bo + (\partial_kM\,\dot o_k)\dot\bo - \tfrac12\nabla_{\bo}(\dot\bo\cdot M\dot\bo)\big],
\end{equation}
where the term $\dot{\mathcal{J}}^TM\dot\bo$ from the time derivative cancels against the term $(\partial^2\bo)[\dot\bx,\cdot\,]^TM\dot\bo$ from $\partial\dot\bo_1/\partial\bx_1$, by the symmetry of second derivatives. The bracket is $M(\ddot\bo + \Gamma_M[\dot\bo,\dot\bo])$ with the Levi-Civita term
\begin{equation}
\label{levi_civita}
(M\,\Gamma_M[\dot\bo,\dot\bo])_a = \partial_kM_{ab}\,\dot o_k\dot o_b - \tfrac12\,\partial_aM_{bk}\,\dot o_b\dot o_k,
\end{equation}
and $\ddot\bo = \mathcal{J}\ddot\bx + (\partial^2\bo)[\dot\bx,\dot\bx]$. Together these give the master equation~(\ref{master_equation}) of the Letter; the variation with respect to $\bx_2$ gives the same equation with the opposite overall sign.

\paragraph*{Limits.} For $\mu_F = \mu = 0$ the master equation is the damped natural gradient $\mathcal{R}\dot\bx = -\mathcal{J}^T\nabla c$, \Leq{damped_natural_gradient}; for the squared cost and $M = \mathbb{I}$ it is the Levenberg--Marquardt flow with damping $\gamma/\gamma_F$~\cite{levenberg1944method,marquardt1963algorithm}. If $\mathcal{J}$ has full row rank and $\gamma\to0$, multiplying by $\mathcal{J}\mathcal{R}^{-1}$ gives $\gamma_FM\dot\bo = -\nabla c$, and for the squared cost $\dot\br = -\br/\gamma_F$ for the residual $\br = \bo - \by$. With output mass, $M = \mathbb{I}$, full-row-rank $\mathcal{J}$ and $\mu,\gamma\to0$: $\mu_F\ddot\bo + \gamma_F\dot\bo + \nabla c = 0$.

\paragraph*{Legendre-dual form of the friction.} For an exponential family with log-partition $\psi(\bo)$, $M = \nabla\nabla\psi$ and mean parameters $\bar\bo = \nabla\psi(\bo)$, the friction can be written in Bateman's form,
\begin{equation}
\label{legendre_friction}
\lagr_F = \tfrac{\gamma_F}{2}\big(\dot{\bar\bo}_1\cdot\bo_2 - \dot{\bar\bo}_2\cdot\bo_1\big),\qquad \dot{\bar\bo}_i = M(\bo_i)\dot\bo_i .
\end{equation}
Its Euler--Lagrange expression for $\bo_1$ is $\tfrac{\gamma_F}{2}\big[(\partial_kM_{ab}\dot o_{1k})o_{2b} + (M\dot\bo_2)_a - \partial_aM_{bk}\,\dot o_{1b}o_{2k} + (M(\bo_2)\dot\bo_2)_a\big]$. The first and third terms cancel because $\partial_kM_{ab} = \partial_a\partial_b\partial_k\psi$ is totally symmetric, and the rest is $\gamma_FM\dot\bo$ in the physical limit: the same friction as Eq.~(\ref{galley_friction}). It couples the natural parameters of one copy to the mean parameters of the other, the two dual coordinate systems of information geometry. The Hessian structure is essential; for a general metric only Galley's form is available.

\section{Hamiltonian and Dirac bracket}
\label{s_hamiltonian}

\paragraph*{Legendre transform.} With the outputs eliminated, the momenta are $\mathbf{p}_1 = \mathcal{G}_1\dot\bx_1 + A_1$ and $\mathbf{p}_2 = -\mathcal{G}_2\dot\bx_2 + A_2$, with the vector potentials~(\ref{vector_potentials}) of the Letter. For $\mu > 0$ the kinetic metrics are invertible, and the Legendre transform gives the Hamiltonian~(\ref{hamiltonian}). One checks identically, off the physical limit, that $\partial\ham/\partial\mathbf{p}_i = \dot\bx_i$ and $\partial\ham/\partial\bx_i|_{\mathbf{p}} = -\partial\lagr/\partial\bx_i|_{\dot\bx}$, so Hamilton's equations are the Euler--Lagrange equations.

\paragraph*{Massless limit.} For $\mu_F = \mu = 0$ the Lagrangian is first order in the velocities, and the momenta are constrained: $\bm\chi_i = \mathbf{p}_i - A_i\approx0$, with $\ham = c(\bo_1) - c(\bo_2)$. Their Poisson brackets are the curl of the vector potentials, $\Gamma(\chi_i^a,\chi_j^b) = \partial A_j^b/\partial x_i^a - \partial A_i^a/\partial x_j^b$. In the physical limit
\begin{equation}
\Gamma(\chi_1^a,\chi_1^b)\PL\Gamma(\chi_2^a,\chi_2^b)\PL0,\qquad \Gamma(\chi_1^a,\chi_2^b)\PL -\mathcal{R}_{ab},
\end{equation}
since $\partial A_1/\partial\bx_1\PL -\tfrac{\gamma_F}{2}\mathcal{J}^TM\mathcal{J}$ is symmetric, while $\partial A_2^b/\partial x_1^a$ and $\partial A_1^a/\partial x_2^b$ each contribute $-\tfrac12\mathcal{R}_{ab}$. For $\gamma > 0$, $\mathcal{R}$ is positive definite and the constraints are second class, with inverse matrix $C^{-1} = \begin{psmallmatrix}0 & \mathcal{R}^{-1}\\ -\mathcal{R}^{-1} & 0\end{psmallmatrix}$. Since $\Gamma(\bx_1,\bm\chi_1) = \mathbb{I}$ and $\Gamma(\bm\chi_2,\bx_2) = -\mathbb{I}$,
\begin{equation}
\Delta(\bx_1,\bx_2) = -\Gamma(\bx_1,\bm\chi_1)\,(C^{-1})_{12}\,\Gamma(\bm\chi_2,\bx_2)\PL\mathcal{R}^{-1},\qquad \Delta(\bx_i,\bx_i)\PL0,
\end{equation}
which is \Leq{bracket_fisher}. Then $\dot\bx_1 = \Delta(\bx_1,\bx_2)\,\partial\ham/\partial\bx_2 = -\mathcal{R}^{-1}\mathcal{J}^T\nabla c$. Off the physical limit the diagonal blocks of $C$ do not vanish: they contain $\bo_1 - \bo_2$ and derivatives of $\mathcal{J}$ and $M$.

\paragraph*{Layers as constraints.} The bracket also follows with the hidden activations of every layer and sample as coordinates, as in Ref.~\cite{holanda2026backpropagation}. The Lagrangian is first order, so all momenta are constrained, $\Psi = \mathbf{p} - \bm\theta(\mathbf{z})$, and the layer equations are holonomic constraints. For $\gamma > 0$ all constraints are second class; the Dirac evolution is the damped natural-gradient flow with $\dot\bo = \mathcal{J}\dot\bx$, and $\Delta(\bx_1,\bx_2) = \mathcal{R}^{-1}$. We computed it exactly for the squared cost and for one softmax sample with cross-entropy ($M = \mathrm{diag}(\mathbf{p}) - \mathbf{p}\mathbf{p}^T$, $\nabla c = \mathbf{p} - \by$; eight parameters, three classes).

\section{Overparameterization as gauge freedom}
\label{s_gauge}

At $\gamma = 0$ the constraint matrix $C$ is singular when $\mathcal{J}^TM\mathcal{J}$ is, in particular when $D > m$. Its null vectors are $(\bm\xi,0)$ and $(0,\bm\xi)$ with $\bm\xi\in\ker(\mathcal{J}^TM\mathcal{J})$, so the combinations $\bm\xi\cdot\bm\chi_i$ are first class. For one sample and two parameters (squared cost) the nullity is 2, with parameter parts in $\ker\mathcal{J}$. For the softmax sample above it is $2\dim\ker(\mathcal{J}^TM\mathcal{J}) = 12$, and includes the logit shift, since $M\mathbf{1} = 0$. With $\gamma > 0$ the flow is Levenberg--Marquardt, and as $\gamma\to0$ it tends to the minimum-norm Gauss--Newton flow $\dot\bx = -\mathcal{J}^+\br/\gamma_F$ (squared cost).

\paragraph*{Charges.} Let $\bm\xi(\bx)$ generate a symmetry of the network, $\mathcal{J}\bm\xi = 0$. Contracting the master equation~(\ref{master_equation}) with $\bm\xi$ removes the whole bracket $\mathcal{J}^T[\dots]$, for any $\mu_F$, $\gamma_F$, $M$ and $c$, and leaves \Leq{charge_law}. We computed this for $o_n = \sum_kb_k(\mathbf{a}_k\cdot\mathbf{u}_n)$, with two hidden units, two samples and $D = 6$, and its $GL(2)$ symmetry, generated by $\bm\xi_E = L_E\bx$ ($\delta A = EA$, $\delta\mathbf{b} = -\mathbf{b}E$). With $q_E = \bm\xi_E\cdot\dot\bx$ the law reads $\mu\dot q_E = \mu\,\dot\bx\cdot L_E\dot\bx - \gamma q_E$. For $\mu = 0$ (Levenberg--Marquardt with isotropic damping), $q_E = 0$ exactly: the rescaling invariants $\tfrac12\bx\cdot L_E\bx$ (for symmetric $L_E$) are conserved, as in gradient flow~\cite{kunin2020neural,tanaka2021noether}. An anisotropic parameter damping, $\gamma R$ in place of $\gamma\mathbb{I}$, breaks them. At $\gamma = 0$ the generators of both copies lie in the kernel of the symplectic form of the doubled flow with output friction, on and off the physical limit, so $\mathbf{p}_i\cdot\bm\xi_E\approx0$ are first-class constraints.

\section{Massive outputs: secondary constraints}
\label{s_mass}

We keep the outputs as coordinates of each copy, with mass, and impose $\bm\phi = \bo - \mathbf{h}_L(\bx)\approx0$ as holonomic constraints; the hidden layers are eliminated by stages, as in Sec.~III of Ref.~\cite{holanda2026backpropagation}. Unlike the massless activations of Ref.~\cite{holanda2026backpropagation}, massive outputs make the preservation of $\bm\phi$ generate the velocity-level secondary constraints $\bm\varphi = \dot\bo - \mathcal{J}\dot\bx\approx0$, written in phase space through the momenta. For $\mu > 0$, $(\bm\phi,\bm\varphi)$ are second class. The Dirac flow gives $\dot\bx = \mathbf{v}$ and $\dot\bo = \mathcal{J}\mathbf{v}$, and preserves the constraints. The reduced momenta $\bar{\mathbf{p}} = \mathbf{p}_{\bx} + \mathcal{J}^T\mathbf{p}_{\bo}$ are canonically conjugate to $\bx$ and obey the reduced equations~(\ref{master_equation}). We computed this exactly for a constant metric and for independent Bernoulli outputs, $M = \mathrm{diag}\,p(1-p)$, with the log-partition replaced by its cubic Taylor polynomial, which is exact for the derivatives used.

For softmax outputs, $M\mathbf{1} = 0$ and the cross-entropy is shift invariant, so the momentum of the logit shift is a primary constraint. Without a network it is first class: the shift is a gauge freedom of the output dynamics. With a network ($\mu > 0$), it is second class together with $\bm\phi$ and the transverse part of $\bm\varphi$, so the network fixes the gauge of the outputs.

\section{The second copy: response field and Green functions}
\label{s_green}

\paragraph*{Response field.} Under the exchange of the copies the Lagrangian~(\ref{doubled_lagrangian}) changes sign, term by term (including the Galley friction, which is odd in $\bo_1 - \bo_2$ and even in $\bo_+$). In the variables $\bx_\pm$, $\bx_{1,2} = \bx_+\pm\tfrac12\bx_-$, the exchange is $\bx_-\to-\bx_-$, so only odd powers of $\bx_-$ occur:
\begin{equation}
\label{response_action}
\lagr = -\bx_-\cdot\big[\mu\ddot\bx_+ + \gamma\dot\bx_+ + \mathcal{J}^T\big(\mu_FM(\ddot\bo + \Gamma_M[\dot\bo,\dot\bo]) + \gamma_FM\dot\bo + \nabla c\big)\big]_{\bx_+} + O(\bx_-^3) + \tfrac{d}{dt}(\dots).
\end{equation}
We computed the absence of even orders and the order-one coefficient explicitly for gradient flow and for the output friction with a residual parameter friction. The difference of the copies is the response field of the Martin--Siggia--Rose formalism~\cite{martin1973statistical,gozzi1989hidden}, the Lagrange multiplier that enforces the training equation. Response functions of the Martin--Siggia--Rose type describe the gradient-flow training of wide networks in dynamical mean-field theory~\cite{bordelon2022self}, as averages over random initializations; here the response field is the second copy of the doubled action, and its response is to a reweighting of the training data. Without noise the correspondence holds to all orders. The exchange makes the Euler--Lagrange expressions of the two copies satisfy $E_2(\bx_1,\bx_2) = -E_1(\bx_2,\bx_1)$, also with a source $\mathbf{h}\cdot\bx_-$ or a reweighting of the data, which are odd too. On $\bx_1 = \bx_2$ the $\bx_-$ equation therefore vanishes identically, and the $\bx_+$ equation is the training equation with the force. With Galley's final condition $\bx_-(T) = 0$, the solution is $\bx_-\equiv0$ with $\bx_+$ the forced classical trajectory, exactly, and the $O(\bx_-^3)$ terms never contribute. The noiseless Martin--Siggia--Rose integral, with the causal discretization, is concentrated on the same trajectory, so its response functions $\langle x(t)\,i\hat x(t_1)\cdots i\hat x(t_n)\rangle$, nonlinear ones included, are the derivatives of $\bx_+$ with respect to the force. We computed the exchange property and the vanishing of the $\bx_-$ equation for the full Lagrangian, and compared the first- and second-order responses of a discrete nonlinear example with the tree diagrams of the Martin--Siggia--Rose formalism. The noise term of that formalism, quadratic in the response field, is even under the exchange and cannot occur in the doubled action; noisy training is outside the present construction. The relation is that of the classical limit of the Keldysh technique, in which the potential difference $U(\Phi_\mathrm{cl} + \hbar\Phi_q) - U(\Phi_\mathrm{cl} - \hbar\Phi_q)$ is expanded to first order in the quantum field, and the Martin--Siggia--Rose action, noise term included, is the high-temperature limit of the Keldysh action~\cite{kamenev2009keldysh}. Here the terms of higher order in $\bx_-$ are kept and shown not to contribute without noise. Varying $\bx_+$ at linear order in $\bx_-$ gives, for gradient flow, $\gamma\dot\bx_- = \nabla\nabla L(\bx_+)\,\bx_-$: the adjoint of the linearized flow, stable backward in time. In these variables the Dirac brackets of Sec.~\ref{s_hamiltonian} are $\Delta(\bx_+,\bx_-) = -\mathcal{R}^{-1}$ and $\Delta(\bx_\pm,\bx_\pm) = 0$.

\paragraph*{Green functions.} Linearized about a trajectory, Eq.~\eqref{response_action} is $\bx_-\cdot\mathcal{D}\bx_+$ with $\mathcal{D} = \mathcal{G}\,d^2/dt^2 + \mathcal{R}\,d/dt + \nabla\nabla L$ plus terms in the velocity (derivatives of $\mathcal{R}$, $\mathcal{G}$ and the Levi-Civita term). The retarded Green function satisfies $\mathcal{D}G_R(t,t') = \delta(t - t')$ with $G_R = 0$ for $t < t'$, and the advanced one is $G_A(t,t') = G_R(t',t)^T$. Without mass, integrating across $t = t'$ gives the jump
\begin{equation}
\label{jump}
G_R(t'^+,t') = \mathcal{R}^{-1}(t') = \Delta(\bx_1,\bx_2),
\end{equation}
locally along any trajectory: the equal-time limit of $G_R - G_A$, as in Peierls' construction of the bracket~\cite{peierls1952commutation}, which Bimonte \emph{et al.} extended to dissipative Langevin dynamics, with brackets built from the retarded and advanced Green functions of the dissipative equation of motion~\cite{bimonte2003peierls}; the doubled formalism realizes the equal-time bracket as the Dirac bracket of the two copies. With mass, $G_R$ is continuous and its time derivative jumps by $\mathcal{G}^{-1}$. About a minimum the coefficients are constant, and $G_R(\tau) = \theta(\tau)\,e^{-\mathcal{R}^{-1}\nabla\nabla L\,\tau}\mathcal{R}^{-1}$, with Laplace transform $(s\mathcal{R} + \nabla\nabla L)^{-1}$, or $(s^2\mathcal{G} + s\mathcal{R} + \nabla\nabla L)^{-1}$ with mass. Then $\lim_{s\to\infty}sG_R(s) = \mathcal{R}^{-1}$, $\lim_{s\to\infty}s^2G_R(s) = \mathcal{G}^{-1}$ with mass, and at a strict minimum
\begin{equation}
\int_0^\infty G_R(\tau)\,d\tau = G_R(s = 0) = (\nabla\nabla L)^{-1},
\end{equation}
whatever $\mathcal{R}$ and $\mathcal{G}$: \Leq{green_limits}.

\paragraph*{Influence functions.} Reweighting example $m$, $\ham\to\ham + e(t)[c^{(m)}(\bo_1) - c^{(m)}(\bo_2)]$, adds the force $-e\nabla c^{(m)}$ to the equation of $\bx_+$. The equal-time response is $-e\,\mathcal{R}^{-1}\nabla c^{(m)}$, and the static response at a strict minimum is $-e(\nabla\nabla L)^{-1}\nabla c^{(m)}$. The proximal Bregman objective of training-data attribution~\cite{bae2022if,grosse2023studying},
\begin{equation}
\Phi(\bx;e) = \gamma_F\sum_nD_c\big(\bo_n(\bx),\bo_n(\bx_s)\big) + e\,c^{(m)}(\bx) + \tfrac{\gamma}{2}|\bx - \bx_s|^2,
\end{equation}
with $D_c$ the Bregman divergence of the cost, is stationary at $\bx_s$ for $e = 0$ and has Hessian $\gamma_F\mathcal{J}^Tc''\mathcal{J} + \gamma$ there. Its linear response is therefore $d\bx^*/de = -(\gamma_F\mathcal{J}^Tc''\mathcal{J} + \gamma)^{-1}\nabla c^{(m)}$: the equal-time response with $M = c''$, the damped Gauss--Newton influence function. For friction on the parameters alone, $\mathcal{R} = \gamma$, the equal-time response is the gradient inner product $\gamma^{-1}\nabla c^{(m)}$ of the first-order methods, which Wei \emph{et al.} derive, with the damped influence function, as approximations of further training from the final model~\cite{wei2025final}. The static limit was proved for stochastic gradient descent by Mlodozeniec \emph{et al.}: unrolled differentiation converges at a local minimum to the influence function, plus a component in the null space of the Hessian~\cite{mlodozeniec2025distributional}; for an interpolating squared cost, where $\nabla\nabla L = \mathcal{J}^T\mathcal{J}$ at the minimum, that null space is $\ker\mathcal{J}$, the gauge directions of Sec.~\ref{s_gauge}. In the doubled formalism the static limit holds for every friction and mass metric. With the loss added and the penalties divided by a step $h$, $\Phi_h = L + (\gamma_F/h)\sum_nD_c + (\gamma/2h)|\bx - \bx_s|^2$ has its stationary point at $\bx_s + h\mathbf{v} + O(h^2)$ with $(\gamma_F\mathcal{J}^Tc''\mathcal{J} + \gamma)\mathbf{v} = -\nabla L(\bx_s)$: one implicit step of the damped natural-gradient flow. The Bregman penalty is the friction on the function, the proximity penalty the friction on the parameters.

\paragraph*{Green functions on the outputs.} For the squared cost and linearized outputs, $\nabla\nabla L = \mathcal{J}^T\mathcal{J}$, with $\mathcal{J}$ of full row rank, the output Green function $\mathcal{J}G_R(s)\mathcal{J}^T$ is:
\begin{itemize}
\item Gauss--Newton ($\mu,\gamma\to0$): $\mathbb{I}/(\gamma_Fs + 1)$, i.e.\ $\theta(\tau)\,e^{-\tau/\gamma_F}\mathbb{I}/\gamma_F$ in time;
\item gradient descent ($\gamma_F = 0$): $K(\gamma s + K)^{-1}$, i.e.\ $\theta(\tau)Ke^{-K\tau/\gamma}/\gamma$, with $K = \mathcal{J}\mathcal{J}^T$;
\item output mass ($\mu,\gamma\to0$): $\mathbb{I}/(\mu_Fs^2 + \gamma_Fs + 1)$, a damped oscillator for every output.
\end{itemize}
For Gauss--Newton the diagonal, single-time-scale response holds along the nonlinear trajectory, not only in the linearization, because $\dot\br = -\br/\gamma_F$ holds for every residual separately (Sec.~\ref{s_eom}).

\section{Discretization of the output-mass action}
\label{s_discrete}

We discretize the doubled action with step $h$ and $\Delta q_k = q_{k+1} - q_k$, as in Galley's slimplectic integrators. For a constant metric,
\begin{multline}
L_d(k) = \tfrac{\mu_F}{2h}\big(\Delta\bo_{1k}\cdot M\Delta\bo_{1k} - \Delta\bo_{2k}\cdot M\Delta\bo_{2k}\big) + \tfrac{\mu}{2h}\big(|\Delta\bx_{1k}|^2 - |\Delta\bx_{2k}|^2\big) - h\,[c(\bo_{1k}) - c(\bo_{2k})]\\
- \tfrac{\gamma_F}{2}(\bo_{1,k+1} - \bo_{2,k+1})\cdot M(\Delta\bo_{1k} + \Delta\bo_{2k}) - \tfrac{\gamma}{2}(\bx_{1,k+1} - \bx_{2,k+1})\cdot(\Delta\bx_{1k} + \Delta\bx_{2k}).
\end{multline}
In the physical limit, $-h\,\partial\sum_kL_d/\partial\bx_{1k} = 0$ reads
\begin{equation}
\label{discrete_el}
\mu_F\mathcal{J}_k^TM(\Delta\bo_k - \Delta\bo_{k-1}) + \mu(\Delta\bx_k - \Delta\bx_{k-1}) + h\gamma_F\mathcal{J}_k^TM\Delta\bo_{k-1} + h\gamma\Delta\bx_{k-1} + h^2\nabla L(\bx_k) = 0.
\end{equation}
Linearizing only the new output difference, $\Delta\bo_k\to\mathcal{J}_k\Delta\bx_k$, gives an explicit step,
\begin{equation}
(\mu_F\mathcal{G}_X + \mu)\Delta\bx_k = (\mu_F - h\gamma_F)\mathcal{J}^TM(\bo_k - \bo_{k-1}) + (\mu - h\gamma)\Delta\bx_{k-1} - h^2\nabla L,\qquad \mathcal{G}_X = \mathcal{J}^TM\mathcal{J}.
\end{equation}
For $\mu = \gamma = 0$, its minimum-norm solution is
\begin{equation}
\Delta\bx_k = \beta\,\mathcal{G}_X^+\mathcal{J}^TM(\bo_k - \bo_{k-1}) - \alpha\,\mathcal{G}_X^+\nabla L,\qquad \beta = 1 - h\gamma_F/\mu_F,\quad \alpha = h^2/\mu_F,
\end{equation}
which is the functional-difference natural heavy ball of Ref.~\cite{nouy2026natural} (their Definition~4.3 and Eq.~(34), with a constant step; their $\beta_k = 1 - h_kb_k$ and $\alpha_k = h_k^2$ at unit mass). For $\mu_F = \gamma_F = 0$ the same step is Polyak's heavy ball with $\alpha = h^2/\mu$ and $\beta = 1 - h\gamma/\mu$~\cite{polyak1964some,holanda2026backpropagation}. Along a smooth path, $\Delta\bo_k - \Delta\bo_{k-1} = h^2(\mathcal{J}\ddot\bx + (\partial^2\bo)[\dot\bx,\dot\bx]) + O(h^3)$, and Eq.~\eqref{discrete_el} divided by $h^2$ tends to the master equation; the output differences supply the geodesic acceleration~\cite{transtrum2012geodesic}.

\paragraph*{Varying metric.} With the kinetic term $\tfrac{\mu_F}{2h}\Delta\bo_k\cdot M(\bo_k)\Delta\bo_k$ and the friction metric evaluated at $\bo_{+,k+1}$, the output part of Eq.~\eqref{discrete_el} becomes $\mu_F\mathcal{J}_k^T[M_k\Delta\bo_k - M_{k-1}\Delta\bo_{k-1} - \tfrac12\partial M_k[\Delta\bo_k,\Delta\bo_k]] + h\gamma_F\mathcal{J}_k^TM_k\Delta\bo_{k-1}$. The lagged metric and the last term form a discrete Levi-Civita connection, and the continuum limit has the term~\eqref{levi_civita}. For a Hessian metric $M = \nabla\nabla\psi$, the kinetic term $\tfrac{\mu_F}{h}D_\psi(\bo_{k+1}\Vert\bo_k)$ and the friction $-\tfrac{\gamma_F}{2}(\bo_{1,k+1} - \bo_{2,k+1})\cdot(\Delta\bar\bo_{1k} + \Delta\bar\bo_{2k})$ give the explicit step
\begin{equation}
\Delta\bx_k = \beta\,\mathcal{G}_k^+\mathcal{J}_k^T(\bar\bo_k - \bar\bo_{k-1}) - \alpha\,\mathcal{G}_k^+\nabla L,\qquad \mathcal{G}_k = \mathcal{J}_k^TM(\bo_k)\mathcal{J}_k,
\end{equation}
with the difference of the mean parameters (for softmax outputs, of the predicted probabilities) and no Christoffel term to evaluate. Its continuum limit contains the Levi-Civita term of the Hessian metric. On a softmax classifier this step gave no speed-up over the natural gradient, while parameter momentum did (Sec.~\ref{s_numerics}); we therefore report it as a structural statement only.

\section{Pipeline delays}
\label{s_pipeline}

\paragraph*{Per-layer kernels.} Layer $\ell$ applies at step $k$ the update computed at step $k - d_\ell$. To linear order the residual obeys $\br[k+1] = \br[k] - h\sum_\ell\mathcal{K}_\ell\,\br[k - d_\ell]$, with $\mathcal{K}_\ell = \mathcal{J}_\ell\mathcal{P}_\ell$ and $\mathcal{P}_\ell$ the rows of the preconditioned gradient map of layer $\ell$. With the push-through identity $(\gamma_F\mathcal{J}^T\mathcal{J} + \gamma)^{-1}\mathcal{J}^T = \mathcal{J}^T(\gamma_FK + \gamma)^{-1}$, applied to the whole network for exact Gauss--Newton and to each block for layer-wise Gauss--Newton, one obtains \Leq{layer_kernels}, valid for every $\gamma$. Since $0\le\mathcal{N}_\ell\le K$, the share $\mathcal{N}_\ell K^{-1}$ has eigenvalues in $[0,1]$, and the shares sum to the identity. If every $\mathcal{J}_\ell$ has rank $m$, then $\mathcal{K}_\ell^{\mathrm{lw}}\to\mathbb{I}/\gamma_F$ as $\gamma\to0$, and the delayed dynamics separates into $m$ copies of \Leq{scalar_delay}.

\paragraph*{Uniform delay.} For $d_\ell = d$ the recursion $r[k+1] = r[k] - a\,r[k-d]$ is stable iff $0 < a < a_d = 2\sin[\pi/(4d + 2)]$~\cite{levin1976note}. Exact Gauss--Newton has the single rate $a = h/\gamma_F$ (as $\gamma\to0$); layer-wise Gauss--Newton has $a = Lh/\gamma_F$, because every layer makes a full step.

\paragraph*{Non-commuting shares.} If the $\mathcal{N}_\ell$ commuted, mode $i$ of exact Gauss--Newton would see the delays with the weights $w_\ell(i) = \theta_\ell(i)/\theta(i)$, and the mode whose kernel sits most in the stalest, input-side layers would set the bound. In the tested networks that mode has a mean delay of 2.1--2.4 against the uniform 1.5 for $s = 1$ (4.2--4.8 against 3.0 for $s = 2$). The commuting approximation overestimates the critical step by 15--35\%, so the non-commutativity costs exact Gauss--Newton more.

\paragraph*{Mechanical reading.} The Rayleigh function of exact Gauss--Newton is $\tfrac{\gamma_F}{2}|\sum_\ell\mathcal{J}_\ell\dot\bx_\ell|^2$, with cross-layer terms $\gamma_F\dot\bx_\ell\cdot\mathcal{J}_\ell^T\mathcal{J}_{\ell'}\dot\bx_{\ell'}$; layer-wise Gauss--Newton keeps $\tfrac{\gamma_F}{2}\sum_\ell|\mathcal{J}_\ell\dot\bx_\ell|^2$. With different delays, the cross-layer friction couples each layer to stale velocities of the others.

\section{Numerical details}
\label{s_numerics}

All networks use $\tanh$ hidden units, a linear output layer and the standard parameterization, $W\sim\mathcal{N}(0,1/\text{fan-in})$. Jacobians are computed by backpropagation and checked against finite differences. The code is openly available~\cite{holanda2026second}.

\paragraph*{Pipeline, small network.} The network is $[3, 12, 12, 12, 1]$, with $m = 12$ samples, so every layer has rank $m$ (the output layer has 13 parameters), and the damping is $\gamma = 10^{-8}$. Linear stability is computed from the companion matrix of the delayed recursion. The critical step of layer-wise Gauss--Newton agrees with Eq.~(\ref{scalar_delay}) to four digits for five initializations, and its best rate at $s = 1$ is 2.6 steps per $e$-fold for all of them, against 4.1--4.6 for exact Gauss--Newton.

\paragraph*{Pipeline, large network (Fig.~\ref{fig_pipeline} of the Letter).} The network is $[8, 64, 64, 64, 64, 1]$ ($D = 13\,121$), regressing a random teacher network $[8, 32, 1]$. Steps use the $m\times m$ form: $\mathbf{v} = -\mathcal{J}^T(\gamma_FK + \gamma)^{-1}\br$ for exact and $\mathbf{v}_\ell = -\mathcal{J}_\ell^T(\gamma_F\mathcal{N}_\ell + \gamma_\ell)^{-1}\br$ for layer-wise Gauss--Newton. The damping is relative to each method's own matrix, $\gamma = 10^{-3}\tr K/m$ and $\gamma_\ell = 10^{-3}\tr\mathcal{N}_\ell/m$. Linear stability at initialization is computed for $m = 64$ and $m = 128$ (at $m = 128$ the output layer has rank $< m$) over three initializations. In nonlinear training each method uses the best step of a scan: full batch on 64 fixed samples (50 steps), and minibatches of 64 out of 1024 samples (300 steps).

\paragraph*{Response along a nonlinear trajectory.} The network is $[3, 16, 16, 1]$ ($D = 337$) with 8 training samples, squared cost and $\gamma_F = 1$. The Gauss--Newton flow $\dot\bx = -(\gamma_F\mathcal{J}^T\mathcal{J} + \gamma)^{-1}\mathcal{J}^T\br$, with $\gamma = 10^{-8}\tr K/m$, is integrated by RK4 (step 0.01, up to $T = 4$). An impulse on the weight of sample $n$ at $t'$ is applied, and its response is measured by central differences. The response of the training outputs matches $-\gamma_F^{-1}e^{-(T - t')/\gamma_F}r_n(t')\delta_{nm}$ to $10^{-7}$; for gradient descent the cross-talk is 0.6--1.0 of the diagonal response.

\paragraph*{Green functions at a minimum.} The network is $[2, 4, 1]$ ($D = 17$) with 40 samples and weight decay $10^{-2}$, which makes the minimum strict. The minimum is found by Levenberg--Marquardt with adaptive damping, to $|\nabla L| = 5\times10^{-9}$; the Hessian eigenvalues there are $0.022$--$180$. For gradient descent and damped Gauss--Newton ($\mathcal{R} = \mathcal{J}^T\mathcal{J} + 10^{-3}$), the response to a step reweighting, integrated to $T = 10^5$, equals $-(\nabla\nabla L)^{-1}\nabla c^{(m)}$ to $2\times10^{-8}$. The response to an impulse follows $e^{-\mathcal{R}^{-1}\nabla\nabla L\,T}\mathcal{R}^{-1}\nabla c^{(m)}$ to $10^{-6}$ at $T = 0.5$ and 2. In Fig.~\ref{fig_green} of the Letter the observable is the output on the reweighted example; gradient descent has $\gamma = \tr(\mathcal{J}^T\mathcal{J})/D = 22.3$, so that its friction metric has the trace of the Gauss--Newton one, and the massive flow has $\mu_F = 1$, $\mu = 10^{-3}$. The lines are the linear response at the minimum, from the generator $B$ of the linearized flow ($\exp(BT)\mathbf{b}$ for the impulse and $B^{-1}(\exp(BT) - \mathbb{I})\mathbf{b}$ for the step); the markers are central differences ($e = \pm10^{-4}$) of the nonlinear flows, integrated with LSODA, and agree with the lines to $2\times10^{-5}$ (gradient descent), $2\times10^{-7}$ (Gauss--Newton) and $3\times10^{-8}$ (with mass), in units of the influence function. For the massive flow the integrated equation is $\mathcal{G}(\bx)\ddot\bx = -[\mathcal{R}(\bx)\dot\bx + \nabla L + e\nabla c^{(m)}]$, without the terms quadratic in the velocity, which do not contribute at linear order about a minimum.

\paragraph*{Momentum on a softmax classifier.} The network is $[2, 12, 12, 3]$ ($D = 231$), trained on 300 points of three noisy spirals with 15\% of the labels flipped, with cross-entropy. The preconditioner is the damped Fisher metric $F + 0.1\,(\tr F/D)\,\mathbb{I}$, $F = \mathcal{J}^TM\mathcal{J}/N$ (smaller damping makes the natural gradient diverge). We scanned $\alpha\le0.6$ and $\beta\le0.9$ over 300 steps and three seeds. Median best final losses: natural gradient 0.133; parameter heavy ball 0.090; projected natural heavy ball 0.118; functional-difference natural heavy ball with the metric at the current point 0.115; mean-parameter step of Sec.~\ref{s_discrete} 0.133 (best $\beta = 0$ on every seed).

\end{document}